\documentclass[aps,prd,twocolumn,superscriptaddress,nofootinbib,longbibliography,floatfix]{revtex4-2}

\usepackage[utf8]{inputenc}
\usepackage[T1]{fontenc}
\usepackage{amsmath,amssymb,bm}
\usepackage{mathrsfs}
\usepackage{graphicx}
\usepackage{tikz}
\usetikzlibrary{arrows.meta,positioning,calc}
\usepackage[colorlinks=true,linkcolor=red!60!black,citecolor=cyan!50!black,urlcolor=cyan!50!black]{hyperref}
\usepackage{orcidlink}

\newcommand{\dd}{\mathrm{d}}
\newcommand{\ms}[1]{\mathsf{#1}}
\newcommand{\tr}{\mathsf{T}}                 
\newcommand{\Trev}{\mathcal{T}}              
\newcommand{\eff}{\mathrm{eff}}
\newcommand{\env}{\mathrm{env}}
\newcommand{\iso}{\mathrm{iso}}
\newcommand{\aniso}{\mathrm{aniso}}
\newcommand{\CL}{\mathrm{CL}}
\newcommand{\bulk}{\mathrm{bulk}}
\newcommand{\fix}{\mathrm{fix}}
\newcommand{\Kp}{\mathscr{K}_{+}}
\newcommand{\Ind}{\mathscr{I}}
\newcommand{\Sch}{\mathscr{S}}
\newcommand{\Hc}{\mathcal{H}}
\newcommand{\hc}{h^{\mathrm{c}}}
\newcommand{\hn}{h^{\mathrm{n}}}
\newcommand{\Pin}{\Pi^{\mathrm{n}}}
\newcommand{\bk}{\mathbf{k}}
\newcommand{\bx}{\mathbf{x}}
\newcommand{\by}{\mathbf{y}}
\newcommand{\br}{\mathbf{r}}
\newcommand{\RR}{\mathbb{R}}
\newcommand{\one}{\mathbf{1}}
\newcommand{\TT}{\mathrm{TT}}
\newcommand{\re}{\operatorname{Re}}
\newcommand{\im}{\operatorname{Im}}
\newcommand{\prlsection}[1]{\emph{#1}---}

\begin{document}

\title{Caldeira--Leggett formulation of linearized gravity}

\author{Pelayo V. Calzada\,\orcidlink{0009-0006-3133-9359}}
\affiliation{Departamento de Física, Universidad de Alicante, Campus de San Vicente del Raspeig, E-03690 Alicante, Spain}
\author{Pedro Bargueño\,\orcidlink{0000-0001-5453-9042}}
\affiliation{Departamento de Física, Universidad de Alicante, Campus de San Vicente del Raspeig, E-03690 Alicante, Spain}


\begin{abstract}
We show that linearized gravity coupled to unconstrained bosonic degrees of freedom takes the Caldeira--Leggett form. We consider a local, diffeomorphism-invariant canonical theory of the metric and a bosonic environment, invariant under time reversal, expanded around Minkowski spacetime with the environment in a stable, homogeneous and isotropic equilibrium at fixed geometry. The quadratic action splits into isotropic and anisotropic homogeneous sectors and scalar, vector and tensor Fourier modes, in each of which the environment is canonically equivalent to a harmonic reservoir bilinearly coupled to the metric. Eliminating the reservoir yields a generalized Langevin equation for the metric perturbations, with the environmental influence encoded in an effective mass, an effective potential and the reservoir’s spectral density. The Caldeira--Leggett form also provides a framework for stochastic gravitational dynamics and for reduced quantization in the original metric variables.
\end{abstract}

\maketitle

\section{Introduction}
\label{sec:intro}
The dynamics of a physical system are often influenced by degrees of freedom (DOFs) whose detailed dynamics are inaccessible. Describing the system then requires a reduced formalism that effectively captures the influence of these unresolved DOFs~\cite{weiss2012,breuer2007}. Within the Hamiltonian framework, such a phenomenological description can be accomplished by representing the unresolved DOFs as an interacting reservoir, leading to the system-plus-reservoir formalism. The paradigmatic realization is the Caldeira--Leggett (CL) model~\cite{ullersma1966,zwanzig1973,caldeira1981,caldeira1983}, in which the environmental influence is represented by a collection of harmonic oscillators bilinearly coupled to the system.

This framework has been applied successfully in many areas of physics and chemistry, such as condensed-matter physics~\cite{hanggi1990,blatter1994,lindoy2023}, quantum optics~\cite{louisell1973,carmichael1993,gardiner2004} and biophysical chemistry~\cite{tanimura2006,ishizaki2009,cao2020}, and it is compelling to explore this approach in gravitation. In this setting, a reservoir may effectively encode the imprint left on the spacetime geometry by DOFs absent from the classical description, quantum-gravitational or otherwise.

\medskip
Open-system methods have already been applied in gravitational contexts. Stochastic gravity~\cite{hu1995,hu2004,hu2020} and the more recent open effective field theories (EFTs)~\cite{salcedo2024,salcedo2026} use the influence functional to integrate out environmental DOFs (quantum matter fields, or DOFs of unspecified microscopic nature in EFTs) and obtain the reduced dynamics of metric perturbations, through a classical stochastic metric in stochastic gravity and through the Schwinger--Keldysh path integral in open EFTs. This formalism is also widely used to describe open quantum systems in quantum field theory~\cite{burrage2019,kading2023,burrage2026,kading2025} and environment-induced decoherence in quantum cosmology~\cite{kiefer1987,padmanabhan1989,hu1993,calzetta2012,hollowood2017,hollowood2018,shandera2018,takeda2025,he2026}. Effective representations of the environment as a harmonic reservoir, following the CL model, have also appeared in specific quantum-gravity settings. In particular, motivated by the picture of spacetime foam as a gas of virtual black holes arising from the gravitational path integral~\cite{hawking1996,addazi2016}, Refs.~\cite{garay1998a,garay1998b,garay1999} modeled its influence on low-energy fields in flat spacetime through a weakly coupled massless field, equivalently represented as a harmonic reservoir. In loop quantum gravity, Ref.~\cite{feller2017} modeled the spin network and matter DOFs surrounding a quantum surface as a harmonic environment bilinearly coupled to it, and studied the resulting decoherence of the surface. In a classical metric setting, the CL model has been applied to the Schwarzschild spacetime as an open system~\cite{calzada2025}, again postulating a harmonic reservoir as an effective description of unresolved DOFs.

\medskip
In these implementations the harmonic reservoir is introduced as an effective description of unspecified DOFs. A natural question is whether this structure can instead be derived from explicit assumptions about the environment. On static spacetimes, harmonic oscillators are the leading-order description of any bosonic Hamiltonian system near a stable equilibrium, which makes the CL representation a natural candidate for environmental perturbations in linearized gravity. In Ref.~\cite{calzada2026iso} we showed that this is indeed the case for the homogeneous and isotropic sector, and analyzed its reduced dynamics. In this paper we extend that result to linear perturbations of Minkowski spacetime on $\RR^3$, including both homogeneous and localized perturbations. We consider a local, diffeomorphism-invariant theory of the metric and additional bosonic DOFs, constituting the environment, which admits an Arnowitt--Deser--Misner (ADM) canonical formulation and is invariant under time reversal. Under these assumptions, we show that the quadratic action splits into independent sectors: the isotropic and anisotropic homogeneous sectors, and the scalar, vector and tensor Fourier modes of the localized perturbations (Secs.~\ref{sec:framework}--\ref{sec:sectors}). In each sector, a time-independent canonical transformation that leaves the metric configuration variables unchanged turns the environment into a harmonic reservoir bilinearly coupled to the metric (Secs.~\ref{sec:quadratic} and~\ref{sec:CL}). Each sector thus takes the form of the multidimensional CL model, with the metric perturbations in the role of the system.

As in the CL model, eliminating the reservoir gives a GLE for the metric perturbations, in which the vacuum linearized gravitational operator is supplemented by a memory term and a stochastic force (Sec.~\ref{sec:GLE}). Likewise, the reduced quantization of the CL model carries over to the original metric variables, with the constraints of the lapse and shift treated through Dirac brackets (Sec.~\ref{sec:quantum}).

\medskip
The paper is organized as follows. Section~\ref{sec:CLmodel} reviews the CL model and its multidimensional version. Section~\ref{sec:framework} introduces the canonical framework, the assumptions on the background, and the class of admissible perturbations. Section~\ref{sec:sectors} introduces the action of spatial rotations and time reversal on the fields and derives the sector decomposition of the quadratic action, and Sec.~\ref{sec:quadratic} evaluates it in each sector. Section~\ref{sec:CL} constructs the CL form. Sections~\ref{sec:GLE} and~\ref{sec:quantum} discuss the reduced classical and quantum dynamics. We conclude in Sec.~\ref{sec:discussion}. The Appendixes collect the technical estimates, symmetry tools, explicit environmental matrices and the homogeneous effective potential. We set $c=1$, denote by $\kappa=8\pi G$ the gravitational coupling, and adopt the metric signature $(-,+,+,+)$.

\section{The Caldeira--Leggett model}
\label{sec:CLmodel}

The CL model results from describing the unresolved DOFs acting on a system as an interacting bosonic environment under two assumptions: the environment stays close to equilibrium, so it may be represented by a reservoir of harmonic oscillators, and the coupling to the system is weak enough to be linearized. For a particle in a potential, with Hamiltonian $H_S=p^2/2M+V(q)$, the CL Hamiltonian reads~\cite{ullersma1966,zwanzig1973,caldeira1981,caldeira1983}
\begin{equation}
H_{\CL}=H_S+\frac12\sum_j\left[p_j^2+\omega_j^2\left(x_j-\frac{\alpha_j}{\omega_j^2}\,q\right)^{\!2}\right],
\label{eq:HCLscalar}
\end{equation}
with $\omega_j$, $p_j$, and $x_j$ the frequency, mass-weighted momentum, and mass-weighted position of the $j$-th oscillator, and $\alpha_j$ the coupling strength at frequency $\omega_j$.

Reduced dynamics for the system are obtained by solving the environmental equations. Through a standard procedure~\cite{weiss2012} this yields, for $t>0$, the GLE
\begin{equation}
M\ddot q+\int_0^t\gamma(t-s)\,\dot q(s)\,\dd s+\frac{\partial V}{\partial q}=\xi(t),
\label{eq:GLEscalar}
\end{equation}
which governs the dynamics of a particle subject to deterministic friction with memory and a stochastic force. The friction term is described by the spectral density
\begin{equation}
J(\omega)\equiv\frac{\pi}{2}\sum_j\frac{\alpha_j^2}{\omega_j}\,\delta(\omega-\omega_j),
\label{eq:Jscalar}
\end{equation}
which determines the damping kernel,
\begin{equation}
\gamma(t)\equiv\frac{2}{\pi}\int_0^\infty\frac{J(\omega)}{\omega}\cos(\omega t)\,\dd\omega,
\label{eq:gammascalar}
\end{equation}
while the force on the right-hand side of Eq.~\eqref{eq:GLEscalar} reads
\begin{multline}
\xi(t)\equiv\sum_j\alpha_j\biggl[\Bigl(x_j(0)-\frac{\alpha_j}{\omega_j^2}\,q(0)\Bigr)\cos(\omega_jt)\\
+\frac{p_j(0)}{\omega_j}\sin(\omega_jt)\biggr].
\label{eq:xiscalar}
\end{multline}

Treating the interacting oscillators as a heat reservoir at temperature $T$, for given initial data of the particle, $\xi$ becomes a Gaussian process with $\langle\xi(t)\rangle=0$ and covariance $\langle\xi(t)\xi(s)\rangle=k_BT\,\gamma(t-s)$~\cite{weiss2012}. This turns the GLE into a stochastic differential equation driven by $\xi$. For potentials that are at most quadratic, the average $\langle q(t)\rangle$ obeys the deterministic form of Eq.~\eqref{eq:GLEscalar} with vanishing right-hand side. Thus, the environmental influence on the average dynamics is entirely encoded in the spectral density, which reflects both the density of reservoir modes at $\omega$ and their coupling strength to the particle. 

Genuinely irreversible dynamics require promoting the reservoir modes to a continuum, treating $J(\omega)$ as a smooth function of frequency~\cite{weiss2012}. Since the microscopic details of the environment are usually unknown, reservoirs are classified according to the low-frequency behavior of the spectral density, $J(\omega)\propto\omega^p$ with $p>0$. The Ohmic case, $p=1$, yields a memoryless friction, $\gamma(t)\propto\delta(t)$, which reduces Eq.~\eqref{eq:GLEscalar} to the standard Langevin equation. It separates the sub-Ohmic regime, $0<p<1$, from the super-Ohmic regime, $p>1$. At high frequencies, however, the power law typically produces ultraviolet divergences and is supplemented by a cutoff $\omega_c$, either sharp or smooth~\cite{weiss2012}.

\medskip
The quantum version follows by promoting the canonical variables in Eq.~\eqref{eq:HCLscalar} to operators satisfying $[\widehat q,\widehat p]=i\hbar$ and $[\widehat x_j,\widehat p_k]=i\hbar\,\delta_{jk}$, with all other canonical commutators vanishing~\cite{weiss2012,breuer2007}. The Heisenberg equations for the reservoir operators can be solved, and the reduced dynamics is governed by a quantum GLE with the same kernel and an operator-valued force $\widehat\xi(t)$ built from the initial operators as in Eq.~\eqref{eq:xiscalar}. For a thermal preparation of the displaced reservoir modes, fluctuations persist at zero temperature,
\begin{multline}
\bigl\langle\widehat\xi(t)\widehat\xi(s)\bigr\rangle=\frac{\hbar}{\pi}\int_0^\infty\! J(\omega)\biggl\{\coth\!\Bigl(\frac{\hbar\omega}{2k_BT}\Bigr)\cos[\omega(t-s)]\\
-i\sin[\omega(t-s)]\biggr\}\dd\omega.
\label{eq:quantumnoisescalar}
\end{multline}

\medskip
The construction extends directly to a system with several coordinates $h\in\RR^m$ and a quadratic Hamiltonian~\cite{weiss2012,zhan2026}. With a mass matrix $\ms M$, a potential matrix $\ms V$ and coupling vectors $c_j\in\RR^m$, the multidimensional CL Hamiltonian is
\begin{multline}
H_{\CL}=\frac12\,\Pi^\tr\ms M^{-1}\Pi+\frac12\,h^\tr\ms V h\\
+\frac12\sum_j\left[p_j^2+\omega_j^2\left(x_j-\frac{c_j^\tr h}{\omega_j^2}\right)^{\!2}\right],
\label{eq:HCLmulti}
\end{multline}
and the spectral density and damping kernel become matrices,
\begin{equation}
\ms J(\omega)\equiv\frac{\pi}{2}\sum_j\frac{c_jc_j^\tr}{\omega_j}\,\delta(\omega-\omega_j),
\label{eq:Jmatrix}
\end{equation}
with $\gamma(t)$ defined from $\ms J$ as in Eq.~\eqref{eq:gammascalar}. This is the structure that linearized gravity acquires in each of the sectors identified below.

\section{Framework}
\label{sec:framework}

\subsection{Canonical action in a fiducial cell}

We consider a local, diffeomorphism-invariant theory of the metric and additional bosonic DOFs on $I\times\RR^3$, with $I\equiv[t_i,t_f]$, that is also invariant under time reversal. We assume that it admits an ADM canonical formulation~\cite{adm1962,kuchar1976} with respect to an adapted foliation. To accommodate homogeneous DOFs, we regulate the spatial integrals with a fiducial cell $\Omega_V$, as commonly done in homogeneous cosmology~\cite{ashtekar2011}. We choose $\Omega_V$ to be a ball of volume $V$ centered at the origin.\footnote{More generally, the derivation holds for piecewise smooth cells $\Omega_V$ of volume $V$ with $B_{aV^{1/3}}\subset\Omega_V$ and $|\partial\Omega_V|\leq bV^{2/3}$, where $B_r\equiv\{\bx:|\bx|<r\}$ and $a,b>0$ are constants, conditions that exclude pathological shapes. For such cells, rotational invariance of the regulated action holds at second order as $V\to\infty$, as follows from Appendix~\ref{app:estimates}, which suffices.} Physical results are obtained by taking $V\to\infty$ at the end of the calculation. The regulated canonical action then reads
\begin{multline}
S_V=\int_{t_i}^{t_f}\!\dd t\int_{\Omega_V}\!\dd^3x\,\bigl[\pi^{ij}\dot\gamma_{ij}+p_I\dot q^I-N\Hc-N^i\Hc_i\bigr]\\
+S_{\partial,V},
\label{eq:SV}
\end{multline}
where $\gamma_{ij}$ is the spatial metric, $\pi^{ij}$ its conjugate momentum density, $N$ the lapse, $N^i$ the shift, and $(q^I,p_I)$, with $I=1,\dots,n$, the canonical pairs of the bosonic DOFs constituting the environment, with values in $\RR^{2n}$.\footnote{More generally, they take values in a $2n$-dimensional symplectic manifold $M$,  where Eq.~\eqref{eq:SV} holds in local Darboux coordinates. This suffices here, since linear perturbations around a background value $\bar z\in M$ take values in the vector space $T_{\bar z}M$ (see Appendix~\ref{sec:pointaction}).} We collect the fields appearing in the action, the canonical variables, and the environmental canonical pairs into
\begin{equation}
\begin{gathered}
\Theta\equiv(N,N^i,\gamma_{ij},\pi^{ij},q^I,p_I),\\
\Psi\equiv(\gamma_{ij},\pi^{ij},q^I,p_I),\qquad z\equiv(q^I,p_I),
\end{gathered}
\label{eq:Thetadef}
\end{equation}
respectively. The Hamiltonian and momentum constraint densities, $\Hc$ and $\Hc_i$, are smooth local functions of the canonical fields and their spatial derivatives up to some finite order $D$.

The action splits into a bulk term $S_{\bulk,V}$ and a boundary term $S_{\partial,V}$. For Dirichlet conditions imposed at the initial and final times, the spacelike Gibbons--Hawking--York term associated with the gravitational action is already included in the bulk ADM action~\cite{poisson2004}, so $S_{\partial,V}$ represents environmental contributions. As for local tensor-field theories~\cite{kuchar1976}, we take these contributions to consist of spatial divergences, arising either from expressing the environmental Lagrangian in its ADM canonical form or from subsequent spatial integrations by parts. We write them formally as
\begin{equation}
S_{\partial,V}=\int\!\dd t\oint_{\partial\Omega_V}\! n_i\,\mathscr{B}^i(\Theta,\partial\Theta,\dots,\partial^{D}\Theta)\,\dd S,
\label{eq:Sboundary}
\end{equation}
where $n_i$ is the outward unit normal to $\partial\Omega_V$, $\partial$ denotes spatial differentiation, and $\mathscr{B}^i$ is a smooth local function of the fields and their derivatives. The total regulated Hamiltonian is then
\begin{equation}
H_V=\int_{\Omega_V}\!\dd^3x\,\bigl(N\Hc+N^i\Hc_i\bigr)-\oint_{\partial\Omega_V}\! n_i\,\mathscr{B}^i\,\dd S.
\label{eq:HV}
\end{equation}

\subsection{\texorpdfstring{Background and admissible perturbations}{Background and admissible perturbations}}

\prlsection{Background solution}%
We expand a one-parameter family of configurations $\Theta_\varepsilon$ around a spatially homogeneous background
\begin{equation}
\Theta_0=(1,0,\delta_{ij},0,\bar q^I,\bar p_I),
\label{eq:background}
\end{equation}
which is invariant under rotations and time reversal and solves the full field equations.

\smallskip
\prlsection{Admissible perturbations}%
We denote the Taylor coefficients of the family by
\begin{equation}
\Theta^{(r)}\equiv\frac{1}{r!}\,\frac{\dd^r\Theta_\varepsilon}{\dd\varepsilon^r}\bigg|_{\varepsilon=0},
\label{eq:coeffs}
\end{equation}
so that
\begin{equation}
\Theta_\varepsilon=\Theta_0+\varepsilon\,\Theta^{(1)}+\varepsilon^2\,\Theta^{(2)}+\mathcal{O}(\varepsilon^3).
\label{eq:Thetaexpansion}
\end{equation}
We split fields into a spatially homogeneous average over $\Omega_V$ and a remainder with zero mean in $\Omega_V$ through the projections
\begin{equation}
\begin{aligned}
(P_{h,V}X)(t)&\equiv\frac1V\int_{\Omega_V}X(t,\bx)\,\dd^3x,\\
(P_{0,V}X)(t,\bx)&\equiv X(t,\bx)-(P_{h,V}X)(t).
\end{aligned}
\label{eq:projections}
\end{equation}
For each order $r=1,2$ we consider smooth perturbations $\Theta^{(r)}=\Theta^{(r)}_h+\Theta^{(r)}_\ell$, with homogeneous and localized components given by\footnote{Uniform convergence is assumed.}
\begin{equation}
\begin{aligned}
\Theta^{(r)}_h(t)&\equiv\lim_{V\to\infty}P_{h,V}\Theta^{(r)},\\
\Theta^{(r)}_\ell(t,\bx)&\equiv\lim_{V\to\infty}P_{0,V}\Theta^{(r)}.
\end{aligned}
\label{eq:homloc}
\end{equation}
We denote by $\vartheta\equiv\Theta^{(1)}$ the linear perturbation and, consistently, by $\vartheta_h$ and $\vartheta_\ell$ its homogeneous and localized components. For the environment, the linear perturbation is $Z\equiv z^{(1)}=(q^{(1),I},p^{(1)}_I)$, so
\begin{equation}
z_\varepsilon=\bar z+\varepsilon Z+\mathcal{O}(\varepsilon^2).
\label{eq:zexpansion}
\end{equation}

The localized part is required to decay rapidly at spatial infinity. Specifically, we require Schwartz regularity of $\vartheta_\ell$ and $\Theta^{(2)}_\ell$ and, at linear order, also of the scalar, vector and tensor (SVT) components of the metric. Writing $g_{\mu\nu}=\eta_{\mu\nu}+\varepsilon h_{\mu\nu}+\mathcal{O}(\varepsilon^2)$, the SVT decomposition of the localized linear perturbation $h_{\ell,\mu\nu}$ is~\cite{jaccard2013}
\begin{equation}
\begin{aligned}
h_{\ell,00}&=-2\alpha,\qquad h_{\ell,0i}=\partial_iB+V_i,\\
h_{\ell,ij}&=-2\phi\,\delta_{ij}+2\Bigl(\partial_i\partial_j-\frac13\delta_{ij}\Delta\Bigr)E\\
&\quad+\partial_iF_j+\partial_jF_i+h^{\TT}_{ij},
\end{aligned}
\label{eq:SVT}
\end{equation}
where $\Delta\equiv\delta^{ij}\partial_i\partial_j$ and
\begin{equation}
\partial^iV_i=\partial^iF_i=0,\qquad\partial^ih^{\TT}_{ij}=0,\qquad\delta^{ij}h^{\TT}_{ij}=0.
\label{eq:SVTconditions}
\end{equation}
Since at linear order $h_{\ell,00}=-2N^{(1)}_\ell$, $h_{\ell,0i}=\delta_{ij}(N^j)^{(1)}_\ell$ and $h_{\ell,ij}=\gamma^{(1)}_{\ell,ij}$, the linear ADM metric perturbations are parametrized by the SVT variables: four scalars $(\alpha,B,\phi,E)$, two transverse vectors $(V_i,F_i)$ and one transverse-traceless (TT) tensor $h^{\TT}_{ij}$. Formally, the regularity conditions imposed are
\begin{equation}
\begin{gathered}
(\alpha,B,\phi,E,V_i,F_i,h^{\TT}_{ij})\in C^\infty\bigl(I,Q^{\mathrm{SVT}}_\ell\bigr),\\
\vartheta_\ell,\ \Theta^{(2)}_\ell\in C^\infty\bigl(I,\Sch(\RR^3;\RR^{16+2n})\bigr),
\end{gathered}
\label{eq:regularity}
\end{equation}
with
\begin{equation}
\begin{aligned}
Q^{\mathrm{SVT}}_\ell&\equiv\Sch(\RR^3)^{\oplus4}\oplus\Sch_T(\RR^3;\RR^3)^{\oplus2}\\
&\quad\oplus\Sch_{TT}(\RR^3;\mathrm{Sym}^2\RR^3),
\end{aligned}
\label{eq:QSVT}
\end{equation}
where $\Sch$ denotes the Schwartz space and $\Sch_T$ and $\Sch_{TT}$ the spaces of transverse and of transverse-traceless Schwartz fields. Thus, for any spatial multi-index $K$,
\begin{equation}
\bigl|\dot\Theta^{(r),a}_\ell(t,\bx)\bigr|+\bigl|\partial_K\Theta^{(r),a}_\ell(t,\bx)\bigr|<C\,(1+|\bx|^2)^{-2}.
\label{eq:decay}
\end{equation}

\smallskip
\prlsection{Stability at fixed geometry}%
We assume that the reference environment $\bar z\equiv(\bar q^I,\bar p_I)$ is a stable stationary point under admissible perturbations at fixed Minkowski geometry, that is, holding
\begin{equation}
N=1,\qquad N^i=0,\qquad\gamma_{ij}=\delta_{ij},\qquad\partial_t\gamma_{ij}=0,
\label{eq:fixedgeometry}
\end{equation}
while the environmental canonical pairs $z=(q^I,p_I)$ are varied.\footnote{The gravitational momenta can vary with $z$, their values being fixed by Hamilton's equation $\delta H_V/\delta\pi^{ij}=\partial_t\gamma_{ij}=0$.} The total Hamiltonian restricted to these conditions is denoted by $H_V^{\fix}[z]$. For the environment, stationarity means
\begin{equation}
\lim_{V\to\infty}\frac{\delta H_V^{\fix}}{\delta z^A}\bigg|_{\bar z}=0,\quad\text{which implies}\quad\frac{\partial\Hc}{\partial z^A}\bigg|_{\Theta_0}=0.
\label{eq:stationarity}
\end{equation}
In particular, $\dot\Theta_0=0$ by Hamilton's equations. Stability means\footnote{The second variation generically grows with $V$ for homogeneous perturbations, so it is normalized by $V$. For localized perturbations no rescaling is needed, since Schwartz decay makes the variations converge.}
\begin{equation}
\begin{aligned}
\lim_{V\to\infty}\frac1V\,\frac{\delta^2H_V^{\fix}}{\delta z^A\delta z^B}\bigg|_{\bar z}[Z_h^A,Z_h^B]&>0,\\
\lim_{V\to\infty}\frac{\delta^2H_V^{\fix}}{\delta z^A\delta z^B}\bigg|_{\bar z}[Z_\ell^A,Z_\ell^B]&>0,
\end{aligned}
\label{eq:stability}
\end{equation}
for all homogeneous variations $Z_h\neq0$ and all localized variations $Z_\ell\neq0$.

\subsection{Perturbative expansion of the action}

The regulated action in Eq.~\eqref{eq:SV} is expanded as
\begin{equation}
S_V[\Theta_\varepsilon]=S_V^{(0)}+\varepsilon S_V^{(1)}+\varepsilon^2S_V^{(2)}+\mathcal{O}(\varepsilon^3).
\label{eq:Sexpansion}
\end{equation}
The zeroth-order term $S_V^{(0)}=S_V[\Theta_0]$ vanishes, since $\Theta_0$ is a static solution of the field equations and the boundary term is null for homogeneous configurations. At first order, the variation of the action vanishes asymptotically,
\begin{equation}
\lim_{V\to\infty}S_V^{(1)}=\lim_{V\to\infty}\left\{\frac{\delta S_{\bulk,V}}{\delta\Theta}\bigg|_{\Theta_0}+\frac{\delta S_{\partial,V}}{\delta\Theta}\bigg|_{\Theta_0}\right\}[\vartheta]=0,
\label{eq:firstorder}
\end{equation}
as shown in Appendix~\ref{app:estimates}. Since $S_V^{(1)}$ is linear in the perturbation, $\delta S_V^{(1)}=S_V^{(1)}\to0$ as $V\to\infty$, so the linearized dynamics is determined by the second-order action,
\begin{equation}
S_V^{(2)}=\frac{\delta S_V}{\delta\Theta^a}\bigg|_{\Theta_0}[\Theta^{(2),a}]+S^{(2)}_{\bulk,V}+\mathscr{R}_{\partial,V},
\label{eq:secondorder}
\end{equation}
where $S^{(2)}_{\bulk,V}$ and $\mathscr{R}_{\partial,V}$ denote the quadratic bulk and boundary actions. For the background values $N^{(0)}=1$ and $(N^i)^{(0)}=0$, they read
\begin{multline}
S^{(2)}_{\bulk,V}\equiv\frac12\frac{\delta^2S_{\bulk,V}}{\delta\Theta^a\delta\Theta^b}\bigg|_{\Theta_0}[\vartheta^a,\vartheta^b]\\
=\int_{t_i}^{t_f}\!\dd t\int_{\Omega_V}\!\dd^3x\,\Biggl[\pi^{(1),ij}\dot\gamma^{(1)}_{ij}+p^{(1)}_I\dot q^{(1),I}\\
-\frac12\sum_{|K|,|L|\leq D}\frac{\partial^2\Hc}{\partial(\partial_K\Psi^a)\,\partial(\partial_L\Psi^b)}\bigg|_{\Psi_0}\!\partial_K\Psi^{(1),a}\,\partial_L\Psi^{(1),b}\\
-\sum_{|K|\leq D}\frac{\partial\bigl(N^{(1)}\Hc+(N^i)^{(1)}\Hc_i\bigr)}{\partial(\partial_K\Psi^a)}\bigg|_{\Psi_0}\partial_K\Psi^{(1),a}\Biggr],
\label{eq:Sbulk2}
\end{multline}
and
\begin{multline}
\mathscr{R}_{\partial,V}\equiv\frac12\frac{\delta^2S_{\partial,V}}{\delta\Theta^a\delta\Theta^b}\bigg|_{\Theta_0}[\vartheta^a,\vartheta^b]
=\frac12\int\!\dd t\oint_{\partial\Omega_V}\!n_i\\
\times\sum_{|K|,|L|\leq D}\frac{\partial^2\mathscr{B}^i}{\partial(\partial_K\Theta^a)\,\partial(\partial_L\Theta^b)}\bigg|_{\Theta_0}\bigl(\partial_K\vartheta^a\bigr)\bigl(\partial_L\vartheta^b\bigr)\,\dd S.
\label{eq:Rboundary}
\end{multline}
Here and below, the superscript $(2)$ on functionals other than $S_V^{(2)}$, such as $S^{(2)}_{\bulk,V}$ and the Hamiltonians $H^{(2)}$, denotes quadratic forms in $\vartheta$. In this framework we derive a CL formulation of the linearized dynamics determined by the quadratic action above.

\section{Sector decomposition of the quadratic action}
\label{sec:sectors}

We decompose the quadratic action using the symmetries shared by the theory and the background. Spatial translations and rotations split it into homogeneous sectors of definite spin and localized Fourier modes of definite helicity, and time reversal restricts the coupling within each sector. We first describe how rotations and time reversal act on the fields.

\subsection{Spatial rotations and time reversal}
\label{sec:symmetries}

Spatial rotations and time reversal act on the spacetime region $I\times\RR^3$ as
\begin{equation}
R(t,\bx)=(t,R\bx),\qquad\tau(t,\bx)=(c-t,\bx),
\label{eq:spacetimemaps}
\end{equation}
with $c\equiv t_i+t_f$, so that $\tau$ maps $I$ onto itself. These maps generate the group $SO(3)\times\mathbb{Z}_2$, with $\mathbb{Z}_2=\{1,\tau\}$. We assume that this group acts linearly on the fields,\footnote{This holds for bosonic tensor fields in suitable coordinates. A group covering $SO(3)\times\mathbb{Z}_2$ may instead act nonlinearly, for instance on an environment with values in a manifold. Appendix~\ref{sec:pointaction} reduces this case to the present one for the linear perturbations that couple to the metric.}
\begin{equation}
\mathscr{G}(R,\tau)\,\Theta(t,\bx)=\rho(R)\,\Trev\,\Theta(c-t,R^{-1}\bx),
\label{eq:groupaction}
\end{equation}
where $\rho, \Trev$ are commuting representations of $SO(3)$ and $\mathbb{Z}_2$, respectively, so that $\mathscr{G}$ is a representation of $SO(3)\times\mathbb{Z}_2$. Under $\rho$, field values decompose into components of definite spin $j=0,1,2,\dots$. For a fixed $\bk\neq0$, the rotations about $\bk$ form the subgroup
\begin{equation}
  SO(2)_{\bk}\equiv\{R\in SO(3):R\bk=\bk\},
\end{equation}
under which they decompose further into components of definite helicity $\lambda=0,1,2,\dots$. These decompositions are described in Appendix~\ref{sec:projectors}.

 \medskip
The invariance of the theory and of the background assumed in Sec.~\ref{sec:framework} reads
\begin{equation}
S_V[\mathscr{G}\Theta]=S_V[\Theta],\qquad\rho(R)\Theta_0=\Trev\Theta_0=\Theta_0.
\label{eq:invariance}
\end{equation}
$N$, $N^i$ and $\gamma_{ij}$ transform as tensor fields under rotations, and as $\Trev(N,N^i,\gamma_{ij})=(N,-N^i,\gamma_{ij})$ under time reversal, as induced by the spacetime metric. The transformation of the remaining fields is constrained by invariance. In suitable coordinates, rotations and time reversal act on the environment by point transformations, without mixing it with the metric, while $\pi^{ij}$ transforms as a tensor field under rotations and is odd under time reversal, as in vacuum. This is shown in Appendix~\ref{sec:pointaction}, where these coordinates are obtained by a point transformation that leaves $N$, $N^i$ and $\gamma_{ij}$ unchanged.

\subsection{Homogeneous--localized decoupling}

The quadratic action $S_V^{(2)}$ admits a decomposition into homogeneous and zero-mean sectors, in terms of the cell-average and zero-mean components
\begin{equation}
\begin{gathered}
\vartheta_{h,V}=P_{h,V}\vartheta,\qquad\vartheta_{0,V}=P_{0,V}\vartheta,\\
\vartheta|_{\Omega_V}=\vartheta_{h,V}+\vartheta_{0,V}.
\end{gathered}
\label{eq:cellsplit}
\end{equation}
Since the background is spatially homogeneous, all coefficients in Eqs.~\eqref{eq:Sbulk2} and~\eqref{eq:Rboundary} are spatially constant. Inserting the decomposition of Eq.~\eqref{eq:cellsplit} splits $S^{(2)}_{\bulk,V}$ into a part quadratic in $\vartheta_{h,V}$, a part quadratic in $\vartheta_{0,V}$, and mixed terms. Mixed terms without spatial derivatives vanish exactly, because
\begin{equation}
\int_{\Omega_V}\vartheta_{0,V}\,\dd^3x=0,\qquad\int_{\Omega_V}\dot\vartheta_{0,V}\,\dd^3x=0,
\label{eq:zeromean}
\end{equation}
and a spatial derivative acting on the cell-average factor gives zero. Every other mixed term is a boundary flux, since for $K_i\geq1$
\begin{equation}
\int_{\Omega_V}\partial_K\vartheta_{0,V}\,\dd^3x=\oint_{\partial\Omega_V}n_i\,\partial_{K-e_i}\vartheta_{0,V}\,\dd S.
\label{eq:flux}
\end{equation}
We denote the sum of these fluxes by $\mathscr{R}_{V,\mathrm{mix}}$. The quadratic action then decomposes as
\begin{equation}
S_V^{(2)}=S^{(2)}_{\bulk,V}[\vartheta_{h,V}]+S^{(2)}_{\bulk,V}[\vartheta_{0,V}]+\mathscr{R}_V,
\label{eq:S2split}
\end{equation}
with remainder
\begin{multline}
\mathscr{R}_V[\vartheta,\Theta^{(2)}]=\frac{\delta S_V}{\delta\Theta^a}\bigg|_{\Theta_0}[\Theta^{(2),a}]\\
+\mathscr{R}_{\partial,V}[\vartheta]+\mathscr{R}_{V,\mathrm{mix}}[\vartheta].
\label{eq:remainder}
\end{multline}

The homogeneous term in Eq.~\eqref{eq:S2split} reduces to $S^{(2)}_{\bulk,V}[\vartheta_{h,V}]=V\,s^{(2)}_h[\vartheta_{h,V}]$, with
\begin{multline}
s^{(2)}_h[\vartheta_{h,V}]\equiv\int_{t_i}^{t_f}\!\dd t\,\biggl[\pi^{(1),ij}_{h,V}\dot\gamma^{(1)}_{h,V,ij}+p^{(1)}_{h,V,I}\,\dot q^{(1),I}_{h,V}\\
-\frac12\frac{\partial^2\Hc}{\partial\Psi^a\partial\Psi^b}\bigg|_{\Psi_0}\Psi^{(1),a}_{h,V}\Psi^{(1),b}_{h,V}\biggr].
\label{eq:shom}
\end{multline}
This simplification follows from two facts. Spatial derivatives of the cell-average fields vanish, so only the $K=L=0$ terms of Eq.~\eqref{eq:Sbulk2} survive. The background also satisfies
\begin{equation}
\frac{\partial\Hc}{\partial\Psi}\bigg|_{\Psi_0}=0,\qquad\frac{\partial\Hc_i}{\partial\Psi}\bigg|_{\Psi_0}=0,
\label{eq:dH0}
\end{equation}
which removes the terms linear in $N^{(1)}$ and $(N^i)^{(1)}$, respectively. The first condition holds because $\Theta_0$ solves the background canonical equations and satisfies Eq.~\eqref{eq:stationarity}. The second follows from spatial diffeomorphism invariance. For a constant vector $\xi^i$, the functional $\int\xi^i\Hc_i\,\dd^3x$ generates the translation $\bx\mapsto\bx+\xi$~\cite{ishamkuchar1985}, which leaves the homogeneous configuration $\Psi_0$ unchanged, so its first variation vanishes at $\Psi_0$.

As $V\to\infty$, the quadratic action reduces to
\begin{equation}
\widetilde S^{(2)}_V\equiv V\,s^{(2)}_h[\vartheta_{h,V}]+S^{(2)}_{\bulk,\RR^3}[\vartheta_\ell],
\label{eq:Stilde}
\end{equation}
as shown in Appendix~\ref{app:estimates}. Homogeneous and localized perturbations thus decouple asymptotically, with quadratic actions $s^{(2)}_h$ (per unit volume) and $S^{(2)}_{\bulk,\RR^3}$, the bulk action of Eq.~\eqref{eq:Sbulk2} over $\RR^3$. Since the difference $S^{(2)}_V-\widetilde S^{(2)}_V$ is a polynomial of degree at most two in the perturbations, its first variation is exactly
\begin{multline}
\delta\bigl\{S_V^{(2)}-\widetilde S_V^{(2)}\bigr\}[\vartheta](W)=\frac12\Bigl[\bigl\{S_V^{(2)}-\widetilde S_V^{(2)}\bigr\}[\vartheta+W]\\
-\bigl\{S_V^{(2)}-\widetilde S_V^{(2)}\bigr\}[\vartheta-W]\Bigr]\xrightarrow[V\to\infty]{}0,
\label{eq:variationlimit}
\end{multline}
so the variational principle commutes with the limit $V\to\infty$, and $\widetilde S^{(2)}_V$ describes the linear dynamics.

\subsection{Homogeneous sector: isotropic--anisotropic decoupling}
\label{sec:homdecoupling}

We show below that rotational invariance of the theory and the background splits the homogeneous quadratic action $s^{(2)}_h[\vartheta_{h,V}]$ into independent spin sectors, with the isotropic and anisotropic parts of the metric perturbations in $j=0$ and $j=2$, respectively. 

\medskip
Since $\rho(R)$ is linear and leaves $\Theta_0$ invariant, the family $\rho(R)\Theta_\varepsilon$ expands as\footnote{Here $\rho(R)\Theta$ implicitly includes the spacetime transformation, $\rho(R)\Theta(t,R^{-1}\bx)$, and similarly for $\rho(R)\vartheta$.}
\begin{equation}
  \rho(R)\Theta_\varepsilon=\Theta_0+\varepsilon\,\rho(R)\vartheta+\varepsilon^2\rho(R)\Theta^{(2)}+\mathcal{O}(\varepsilon^3).
\end{equation}
Comparing the coefficients of $\varepsilon^2$ in $S_V[\rho(R)\Theta_\varepsilon]=S_V[\Theta_\varepsilon]$ then shows that $S^{(2)}_V$ is invariant under rotation of its arguments, and since $S^{(2)}_V-\widetilde S^{(2)}_V\to0$,
\begin{equation}
\lim_{V\to\infty}\Bigl(\widetilde S^{(2)}_V[\rho(R)\vartheta]-\widetilde S^{(2)}_V[\vartheta]\Bigr)=0,
\label{eq:S2rotinv}
\end{equation}
for every $R\in SO(3)$. For a homogeneous perturbation, $\vartheta=\vartheta_h$, Eqs.~\eqref{eq:Stilde} and~\eqref{eq:S2rotinv} give
\begin{equation}
  \lim_{V\to\infty}V\bigl(s^{(2)}_h[\rho(R)\vartheta_h]-s^{(2)}_h[\vartheta_h]\bigr)=0,
\end{equation}
and since $s^{(2)}_h$ does not depend on $V$, 
\begin{equation}
  s^{(2)}_h[\rho(R)\vartheta_h]=s^{(2)}_h[\vartheta_h].
\end{equation}
By Eq.~\eqref{eq:shom}, $s^{(2)}_h$ is a quadratic functional, so $s^{(2)}_h[\vartheta]=B[\vartheta,\vartheta]$ for a unique symmetric bilinear functional $B$, and polarization\footnote{$B[\vartheta,\vartheta']=\frac12\bigl\{s^{(2)}_h[\vartheta+\vartheta']-s^{(2)}_h[\vartheta]-s^{(2)}_h[\vartheta']\bigr\}$.} shows that $B$ is rotation invariant,
\begin{equation}
B[\rho(R)\vartheta,\rho(R)\vartheta']=B[\vartheta,\vartheta'].
\label{eq:Binv}
\end{equation}
We decompose the homogeneous perturbation into spin components,
\begin{equation}
\vartheta_{h,V}=\sum_{j\geq0}\vartheta_{j,V},
\label{eq:spinsplit}
\end{equation}
where $\vartheta_{j,V}$ has spin $j$. By Eq.~\eqref{eq:Binv}, components of different spin do not couple, as shown in Appendix~\ref{sec:projectors},
\begin{equation}
B[\vartheta_{j,V},\vartheta_{j',V}]=0,\qquad j\neq j'.
\label{eq:spindecoupling}
\end{equation}
Thus the homogeneous quadratic action splits into independent spin sectors.

The spatial metric variables $\gamma^{(1)}_{h,V,ij}$ and $\pi^{(1),ij}_{h,V}$ are symmetric two-tensors, so they lie in the sectors $j=0$ and $j=2$ [see Eq.~\eqref{eq:homogeneousmetric}], which we call isotropic and anisotropic, $\vartheta_{\iso,V}\equiv\vartheta_{0,V}$ and $\vartheta_{\aniso,V}\equiv\vartheta_{2,V}$. Thus
\begin{multline}
s^{(2)}_h[\vartheta_{h,V}]=s^{(2)}_h[\vartheta_{\iso,V}]+s^{(2)}_h[\vartheta_{\aniso,V}]\\
+\sum_{j\neq0,2}s^{(2)}_h[\vartheta_{j,V}].
\label{eq:shsplit}
\end{multline}
Since lapse and shift do not enter $s^{(2)}_h$, the last sum contains only environmental perturbations, decoupled from the homogeneous metric, and we discard it.

\subsection{Localized sector: decoupling of Fourier and helicity modes}

We now decompose the localized quadratic action $S^{(2)}_{\bulk,\RR^3}[\vartheta_\ell]$ into independent Fourier modes, and show that each mode further splits into decoupled helicity sectors.

\subsubsection{Real Fourier coordinates}

A localized real field $\mathscr{F}(t,\bx)$ of any tensor type admits the componentwise Fourier representation
\begin{equation}
\begin{aligned}
\mathscr{F}(t,\bx)&=\int_{\RR^3}\!\frac{\dd^3k}{(2\pi)^3}\,\widehat{\mathscr{F}}_{\bk}(t)\,e^{i\bk\cdot\bx},\\
\widehat{\mathscr{F}}_{-\bk}(t)&=\widehat{\mathscr{F}}_{\bk}(t)^*.
\end{aligned}
\label{eq:Fourier}
\end{equation}
Reality relates the modes at $\bk$ and $-\bk$, so we keep only $\bk$ in the half-space $\Kp\equiv\{\bk\in\RR^3\,|\,k_3>0\}$ and describe each mode by the real Fourier vector
\begin{equation}
\begin{aligned}
\mathscr{F}_{\bk}(t)&\equiv\sqrt2\,\bigl(\re\widehat{\mathscr{F}}_{\bk}(t),\,\im\widehat{\mathscr{F}}_{\bk}(t)\bigr)\\
&\equiv\bigl(\mathscr{F}_r(t)\bigr)_{r=1}^2,
\end{aligned}
\label{eq:realFourier}
\end{equation}
where each $\mathscr{F}_r$ has the same components as $\mathscr{F}$, and their dependence on $\bk$ is left implicit. For $\mathscr{F}=\vartheta_\ell$, this defines $\vartheta_{\bk}$. Multiplication of a Fourier mode by $a+ib$, with $a(t,\bk),b(t,\bk)\in\RR$, acts on the index $r$ as the matrix
\begin{equation}
a+ib\quad\longleftrightarrow\quad\begin{pmatrix}a&-b\\ b&a\end{pmatrix}.
\label{eq:complexreal}
\end{equation}

\subsubsection{Decoupling of Fourier modes}

Since the quadratic bulk action, Eq.~\eqref{eq:Sbulk2}, has constant coefficients, it decouples into independent Fourier blocks,
\begin{equation}
\begin{aligned}
S^{(2)}_{\bulk,\RR^3}[\vartheta_\ell]&=\int_{\RR^3}\!\frac{\dd^3k}{(2\pi)^3}\,\widehat S^{(2)}_{\bk}\bigl[\widehat\vartheta_{\bk}\bigr],\\
\widehat S^{(2)}_{-\bk}\bigl[\widehat\vartheta_{-\bk}\bigr]&=\Bigl(\widehat S^{(2)}_{\bk}\bigl[\widehat\vartheta_{\bk}\bigr]\Bigr)^{\!*},
\end{aligned}
\label{eq:Fourierblocks}
\end{equation}
Defining the real quadratic functional
\begin{equation}
S^{(2)}_{\bk}[\vartheta_{\bk}]\equiv\widehat S^{(2)}_{\bk}[\widehat\vartheta_{\bk}]+\widehat S^{(2)}_{-\bk}[\widehat\vartheta_{-\bk}]=2\re\widehat S^{(2)}_{\bk}[\widehat\vartheta_{\bk}],
\label{eq:realblockdef}
\end{equation}
the localized action is decomposed into independent real Fourier blocks,
\begin{equation}
S^{(2)}_{\bulk,\RR^3}[\vartheta_\ell]=\int_{\Kp}\!\frac{\dd^3k}{(2\pi)^3}\,S^{(2)}_{\bk}[\vartheta_{\bk}].
\label{eq:realblocks}
\end{equation}

\subsubsection{Decoupling of helicity sectors}

A rotation $R\in SO(3)$ acts on a Fourier mode $\widehat\vartheta_{\bk}(t)$ as $\rho(R)\widehat\vartheta_{R^{-1}\bk}(t)$. Rotational invariance of the quadratic action then reads
\begin{equation}
\int_{\RR^3}\!\frac{\dd^3k}{(2\pi)^3}\,\widehat S^{(2)}_{\bk}\bigl[\rho(R)\widehat\vartheta_{R^{-1}\bk}\bigr]=\int_{\RR^3}\!\frac{\dd^3k}{(2\pi)^3}\,\widehat S^{(2)}_{\bk}\bigl[\widehat\vartheta_{\bk}\bigr].
\label{eq:rotFourier}
\end{equation}
Hence, for any $R\in SO(3)$,\footnote{The identity holds for arbitrary real Fourier packets, so it holds for almost every $\bk$. Since $\widehat S^{(2)}_{\bk}$ is continuous, it then holds for every $\bk\neq0$.}
\begin{equation}
\widehat S^{(2)}_{R\bk}\bigl[\rho(R)\widehat\vartheta_{\bk}\bigr]=\widehat S^{(2)}_{\bk}\bigl[\widehat\vartheta_{\bk}\bigr].
\label{eq:Fourierinv}
\end{equation}
For fixed $\bk\neq0$ and a rotation around $\bk$, $R\in SO(2)_{\bk}$, this reduces to invariance of each Fourier block and, since $\rho(R)$ is real, of each real Fourier block,
\begin{equation}
S^{(2)}_{\bk}\bigl[\rho(R)\vartheta_{\bk}\bigr]=S^{(2)}_{\bk}\bigl[\vartheta_{\bk}\bigr],\qquad R\in SO(2)_{\bk}.
\label{eq:SO2inv}
\end{equation}
At fixed $\bk\neq0$, the real Fourier block action can be written as $S^{(2)}_{\bk}[\vartheta_{\bk}]=B_{\bk}[\vartheta_{\bk},\vartheta_{\bk}]$, where $B_{\bk}$ is its associated symmetric bilinear functional. By polarization, its invariance under $SO(2)_{\bk}$ follows from that of $S^{(2)}_{\bk}$, giving
\begin{equation}
B_{\bk}\bigl[\rho(R)\vartheta_{\bk},\vartheta'_{\bk}\bigr]=B_{\bk}\bigl[\vartheta_{\bk},\rho(R^{-1})\vartheta'_{\bk}\bigr]
\label{eq:Bkinv}
\end{equation}
for $R\in SO(2)_{\bk}$.

At fixed $\bk\neq0$, we decompose the real Fourier vector into helicity components,
\begin{equation}
\vartheta_{\bk}=\sum_{\lambda\geq0}\vartheta_{\bk,\lambda},
\label{eq:helicitysplit}
\end{equation}
where $\vartheta_{\bk,\lambda}$ has helicity $\lambda$ under $SO(2)_{\bk}$. By Eq.~\eqref{eq:Bkinv}, components of different helicity do not couple, as in the homogeneous sector,
\begin{equation}
B_{\bk}[\vartheta_{\bk,\lambda},\vartheta_{\bk,\lambda'}]=0,\qquad\lambda\neq\lambda'.
\label{eq:helicitydecoupling}
\end{equation}
Each real Fourier block of the action therefore decouples into real helicity sectors, and the localized action is decomposed as
\begin{equation}
S^{(2)}_{\bulk,\RR^3}[\vartheta_\ell]=\sum_{\lambda\geq0}\int_{\Kp}\!\frac{\dd^3k}{(2\pi)^3}\,S^{(2)}_{\bk}\bigl[\vartheta_{\bk,\lambda}\bigr].
\label{eq:localizedsplit}
\end{equation}

\section{Quadratic action in each sector}
\label{sec:quadratic}

We now determine the explicit quadratic action in each of the decoupled sectors. After introducing the corresponding metric configuration variables, we evaluate the quadratic vacuum gravitational action and use its Hamiltonian as a reference for the gravity--environment theory.

\subsection{Metric configuration variables by sector}

\subsubsection{Homogeneous metric variables}

We consider the metric components of the cell-average projection $\vartheta_{h,V}$. Since the homogeneous lapse and shift do not enter $s^{(2)}_h$, we describe the spatial metric perturbation. It is decomposed into trace and traceless parts in a real orthonormal basis of symmetric traceless matrices $T^d_{ij}$, $d=1,\dots,5$,
\begin{equation}
\gamma^{(1)}_{h,V,ij}=\varphi_V\,\delta_{ij}+\sum_{d=1}^5s_{d,V}\,T^d_{ij}.
\label{eq:homogeneousmetric}
\end{equation}
Under the action of $SO(3)$, this decomposition separates the first-order metric perturbation into the isotropic spin-0 variable $\varphi_V$ and the anisotropic spin-2 variables $(s_{d,V})_{d=1}^5$.

\subsubsection{Localized metric variables}

We describe the metric components of the localized perturbation $\vartheta_\ell$ using the SVT decomposition of Eq.~\eqref{eq:SVT}. In Poisson gauge, $B=E=F_i=0$, the ADM perturbations are decomposed in terms of $(\alpha,\phi,V_i,h^{\TT}_{ij})$ as
\begin{equation}
\begin{gathered}
N^{(1)}_\ell=\alpha,\qquad\delta_{ij}(N^j)^{(1)}_\ell=V_i,\\
\gamma^{(1)}_{\ell,ij}=-2\phi\,\delta_{ij}+h^{\TT}_{ij}.
\end{gathered}
\label{eq:Poisson}
\end{equation}
Following Eq.~\eqref{eq:realFourier}, each SVT variable $\mathscr{F}$ is written as a real Fourier vector, $\mathscr{F}_{\bk}=(\mathscr{F}_r)_{r=1}^2$, with the dependence on $\bk\in\Kp$ left implicit. For each $\bk$, the transverse vector and TT tensor perturbations have two independent polarizations, which we expand in time-independent real orthonormal bases $\{\epsilon^a_{\bk}\}_{a=1}^2$ and $\{e^a_{\bk}\}_{a=1}^2$,
\begin{equation}
V_{i,r}=\sum_{a=1}^2V_{a,r}\,\epsilon^a_{\bk,i},\qquad h^{\TT}_{ij,r}=\sum_{a=1}^2h_{a,r}\,e^a_{\bk,ij},
\label{eq:polarizations}
\end{equation}
with $r=1,2$.
For each mode $\bk\neq0$, the SVT decomposition is precisely the helicity decomposition under $SO(2)_{\bk}$, with scalar, vector and tensor components carrying helicity $\lambda=0,1,2$, respectively~\cite{baumann2009}. Thus, the metric configuration variables are $(\alpha_r,\phi_r)$, $V_{a,r}$ and $h_{a,r}$ in the scalar, vector and tensor sectors, respectively.

\subsubsection{Unified formalism}

\begin{figure*}[t]
\centering
\begin{tikzpicture}[
  font=\small,
  box/.style={draw, rounded corners=2pt, align=center, inner sep=4pt, minimum height=8mm},
  leaf/.style={box, minimum width=27mm, fill=black!4},
  arr/.style={-{Stealth[length=2mm]}, thick}
]
\node[box] (top) at (0,0) {Linear perturbation\\ $\vartheta(t,\bx)=\vartheta_h(t)+\vartheta_\ell(t,\bx)$};
\node[box] (hom) at (-4.9,-1.7) {Homogeneous\\ (cell average over $\Omega_V$)};
\node[box] (loc) at (3.4,-1.7) {Localized\\ (Fourier modes $\bk\in\Kp$)};
\node[leaf] (iso) at (-6.6,-3.6) {Isotropic\\ $\sigma=(\iso,V)$};
\node[leaf] (ani) at (-3.2,-3.6) {Anisotropic\\ $\sigma=(\aniso,V)$};
\node[leaf] (sca) at (0.2,-3.6) {Scalar\\ $\sigma=(\bk,0)$};
\node[leaf] (vec) at (3.6,-3.6) {Vector\\ $\sigma=(\bk,1)$};
\node[leaf] (ten) at (7.0,-3.6) {Tensor\\ $\sigma=(\bk,2)$};
\draw[arr] (top) -- (hom);
\draw[arr] (top) -- (loc);
\draw[arr] (hom) -- (iso);
\draw[arr] (hom) -- (ani);
\draw[arr] (loc) -- (sca);
\draw[arr] (loc) -- (vec);
\draw[arr] (loc) -- (ten);
\end{tikzpicture}
\caption{Sector decomposition of the quadratic action in the limit $V\to\infty$. Rotational invariance separates the homogeneous part into isotropic and anisotropic sectors, and each real Fourier block of the localized part into helicity sectors. The metric variables of each sector $\sigma$ are listed in Table~\ref{tab:variables}.}
\label{fig:sectors}
\end{figure*}
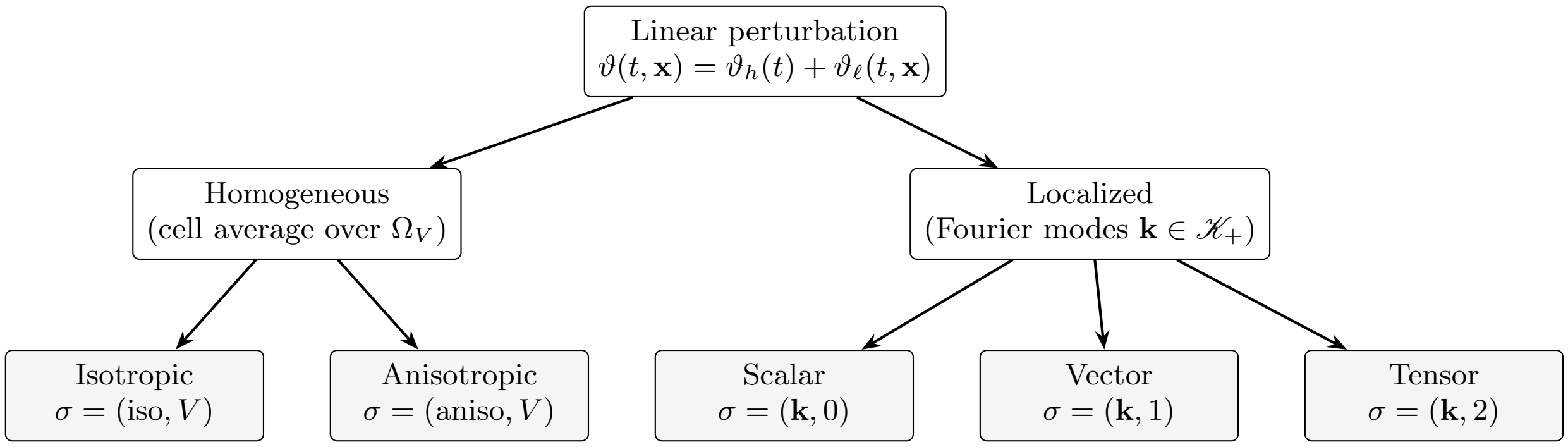

We label each sector by $\sigma\in\Ind$, where
\begin{equation}
\Ind\equiv\{(\iso,V),(\aniso,V)\}\sqcup\bigl(\Kp\times\{0,1,2\}\bigr).
\label{eq:labelspace}
\end{equation}
The first two labels denote the isotropic and anisotropic homogeneous sectors, while $(\bk,\lambda)\in\Kp\times\{0,1,2\}$ labels localized modes by wavevector and helicity. In each sector we collect the linear metric variables into
\begin{equation}
h_\sigma=\bigl(\hc_\sigma,\hn_\sigma\bigr)^\tr,
\label{eq:hsigma}
\end{equation}
which separates the canonical spatial-metric coordinates $\hc_\sigma$ from the noncanonical lapse and shift variables $\hn_\sigma$, as listed in Table~\ref{tab:variables}. Similarly, we group the environmental canonical pairs, and all the linear variables of the sector, into
\begin{equation}
Z_\sigma\equiv(Q_\sigma,P_\sigma),\qquad\vartheta_\sigma\equiv(h_\sigma,\pi_\sigma,Z_\sigma).
\label{eq:Zsigma}
\end{equation}
Here $\pi_\sigma$ is the momentum conjugate to $\hc_\sigma$ in the coupled theory, taken per unit fiducial cell volume $V$ in the homogeneous sectors; this convention applies throughout to all sector-labeled momenta. Likewise, the quadratic action in each sector is denoted by
\begin{equation}
S^{(2)}_\sigma[\vartheta_\sigma]\equiv
\begin{cases}
s^{(2)}_h[\vartheta_\sigma],&\sigma=(\iso,V),(\aniso,V),\\[2pt]
S^{(2)}_{\bk}[\vartheta_{\bk,\lambda}],&\sigma=(\bk,\lambda).
\end{cases}
\label{eq:Ssigma}
\end{equation}
The homogeneous sector actions are denoted per unit fiducial cell volume and enter the total action with a factor of $V$, as in Eq.~\eqref{eq:Stilde}. The structure of the decomposition is summarized in Fig.~\ref{fig:sectors}.

\begin{table}[b]
\caption{Canonical and noncanonical metric variables by sector $\sigma$, with localized sectors at fixed $\bk\in\Kp$ in Poisson gauge. Here $d=1,\dots,5$ labels the homogeneous anisotropic components, $a=1,2$ labels the vector and tensor polarizations, and $r=1,2$ labels the real Fourier components.}
\label{tab:variables}
\begin{ruledtabular}
\begin{tabular}{lccccc}
 & Isotropic & Anisotropic & Scalar & Vector & Tensor\\
 & ($j=0$) & ($j=2$) & ($\lambda=0$) & ($\lambda=1$) & ($\lambda=2$)\\
\hline
$\sigma$ & $\iso,V$ & $\aniso,V$ & $\bk,0$ & $\bk,1$ & $\bk,2$\\
$\hc_\sigma$ & $\varphi_V$ & $s_{d,V}$ & $\phi_r$ & --- & $h_{a,r}$\\
$\hn_\sigma$ & --- & --- & $\alpha_r$ & $V_{a,r}$ & ---\\
\end{tabular}
\end{ruledtabular}
\end{table}

Regarding $\vartheta_\sigma$ as fields on $\Ind$ lets us treat homogeneous and localized components within a single framework. The symplectic structure and the canonical quadratic action can then be written compactly in terms of the measure $\nu$ on $\Ind$, defined by
\begin{multline}
\int_{\Ind}\!\dd\nu(\sigma)\,f_\sigma\equiv V\bigl(f_{(\iso,V)}+f_{(\aniso,V)}\bigr)\\
+\sum_{\lambda=0}^2\int_{\Kp}\!\frac{\dd^3k}{(2\pi)^3}\,f_{\bk,\lambda},
\label{eq:measure}
\end{multline}
for $V>0$ and $f\in L^1(\Ind,\nu;\RR)$. With this notation, the decomposition of the quadratic action into sectors derived above can be formally written in Hamiltonian form as
\begin{align}
S^{(2)}[\vartheta]&=\int_{\Ind}\!\dd\nu(\sigma)\,S^{(2)}_\sigma[\vartheta_\sigma]\nonumber\\
&=\int_I\!\dd t\int_{\Ind}\!\dd\nu(\sigma)\,\Bigl[\pi_\sigma^\tr\dot h^{\mathrm{c}}_\sigma+P_\sigma^\tr\dot Q_\sigma-H^{(2)}_\sigma\Bigr]\nonumber\\
&\quad+o(1),
\label{eq:unifiedaction}
\end{align}
where $o(1)$ denotes corrections vanishing as $V\to\infty$. For the homogeneous sectors, the dependence on $V$ enters through the measure $\nu$ and the sector variables $\vartheta_{(s,V)}$. Physical results are obtained by taking the limit $V\to\infty$ at the end of the calculation, where the $o(1)$ correction vanishes.

\subsection{Vacuum gravitational action}

We first consider the quadratic vacuum gravitational action, written in terms of the variables above, for which
\begin{equation}
\begin{aligned}
\Hc_g&=\frac{2\kappa}{\sqrt\gamma}\Bigl(\pi^{ij}\pi_{ij}-\frac12\pi^2\Bigr)-\frac{\sqrt\gamma}{2\kappa}\,{}^{(3)}\!R,\\
\Hc_{i,g}&=-2D_j\pi^j{}_i.
\end{aligned}
\label{eq:vacuumconstraints}
\end{equation}

\subsubsection{Isotropic and anisotropic sectors}

Decomposing both the metric and the vacuum momentum as in Eq.~\eqref{eq:homogeneousmetric} splits the gravitational action into isotropic and anisotropic parts, $s^{(2)}_{g,h}=s^{(2)}_{g,\iso}+s^{(2)}_{g,\aniso}$, with~\cite{higuchi2020}
\begin{equation}
\begin{aligned}
s^{(2)}_{g,\iso}&\equiv\int_I\!\dd t\,\bigl(\ms p_{\varphi,V}\,\dot\varphi_V-H^{(2)}_{g,\iso}\bigr),\\
s^{(2)}_{g,\aniso}&\equiv\int_I\!\dd t\,\Bigl(\sum_{d=1}^5\ms p_{d,V}\,\dot s_{d,V}-H^{(2)}_{g,\aniso}\Bigr),
\end{aligned}
\label{eq:vacuumhomaction}
\end{equation}
and
\begin{equation}
H^{(2)}_{g,\iso}\equiv-\frac\kappa3\,\ms p_{\varphi,V}^2,\qquad H^{(2)}_{g,\aniso}\equiv2\kappa\sum_{d=1}^5\ms p_{d,V}^2.
\label{eq:vacuumhomH}
\end{equation}
The isotropic Hamiltonian formally describes a free particle with negative mass $-3/(2\kappa)$, while the anisotropic Hamiltonian describes five free particles, each with positive mass $1/(4\kappa)$.

\subsubsection{Scalar, vector and tensor sectors}

We next evaluate the localized vacuum gravitational action, working in Fourier space with the metric variables listed in Table~\ref{tab:variables}. Up to temporal endpoint terms, the quadratic Einstein--Hilbert action separates into scalar, vector and tensor contributions, corresponding to the real helicity sectors $\lambda=0,1,2$, respectively. In Poisson gauge, the action reads
\begin{multline}
S^{(2)}_{g,\RR^3}\Big|_{\mathrm{Poisson}}=\frac{1}{2\kappa}\int_{\Kp}\!\frac{\dd^3k}{(2\pi)^3}\int_I\!\dd t\\
\times\Bigl[\mathscr{L}^{(2)}_{g,\bk,\mathrm S}+\mathscr{L}^{(2)}_{g,\bk,\mathrm V}+\mathscr{L}^{(2)}_{g,\bk,\mathrm T}\Bigr],
\label{eq:PoissonLagrangian}
\end{multline}
where the Lagrangians for the real Fourier components are~\cite{jaccard2013}
\begin{equation}
\begin{aligned}
\mathscr{L}^{(2)}_{g,\bk,\mathrm S}&=2\sum_{r=1}^2\bigl[-3\dot\phi_r^2+k^2\phi_r^2-2k^2\alpha_r\phi_r\bigr],\\
\mathscr{L}^{(2)}_{g,\bk,\mathrm V}&=\frac{k^2}{2}\sum_{a,r=1}^2V_{a,r}^2,\\
\mathscr{L}^{(2)}_{g,\bk,\mathrm T}&=\frac14\sum_{a,r=1}^2\bigl[\dot h_{a,r}^2-k^2h_{a,r}^2\bigr].
\end{aligned}
\label{eq:SVTLagrangians}
\end{equation}
Including the action prefactor $1/(2\kappa)$, the vacuum canonical momenta are
\begin{equation}
\ms p_{\phi,r}=-\frac6\kappa\,\dot\phi_r,\qquad\ms p_{a,r}\equiv\frac{1}{4\kappa}\,\dot h_{a,r},\qquad r=1,2,
\label{eq:vacuummomenta}
\end{equation}
and the Legendre transform yields the sector Hamiltonians
\begin{equation}
\begin{aligned}
H^{(2)}_{g,\bk,\mathrm S}&=\sum_{r=1}^2\Bigl[-\frac{\kappa}{12}\,\ms p_{\phi,r}^2-\frac{k^2}{\kappa}\phi_r^2+\frac{2k^2}{\kappa}\alpha_r\phi_r\Bigr],\\
H^{(2)}_{g,\bk,\mathrm V}&=-\frac{k^2}{4\kappa}\sum_{a,r=1}^2V_{a,r}^2,\\
H^{(2)}_{g,\bk,\mathrm T}&=\sum_{a,r=1}^2\Bigl[2\kappa\,\ms p_{a,r}^2+\frac{k^2}{8\kappa}h_{a,r}^2\Bigr].
\end{aligned}
\label{eq:SVTHamiltonians}
\end{equation}
For each real Fourier component $r$, the scalar Hamiltonian formally describes an oscillator with negative mass $-6/\kappa$ and frequency $k/\sqrt3$, coupled to the lapse. The tensor Hamiltonian describes two TT oscillators, each with positive mass $1/(4\kappa)$ and frequency $k$. The vector sector has no canonical kinetic term.

\subsubsection{Gravitational matrix action}

The vacuum gravitational actions derived above take the common matrix form
\begin{equation}
\begin{aligned}
S^{(2)}_{g,\sigma}&=\int_I\!\dd t\,\Bigl[\ms p_\sigma^\tr\dot h^{\mathrm c}_\sigma-H^{(2)}_{g,\sigma}\Bigr],\\
H^{(2)}_{g,\sigma}&\equiv\frac12\,\ms p_\sigma^\tr\ms K_\sigma\ms p_\sigma+\frac12\,h_\sigma^\tr\ms V_\sigma h_\sigma,
\end{aligned}
\label{eq:vacuummatrix}
\end{equation}
where, for each sector $\sigma$, $h_\sigma$ is defined in Table~\ref{tab:variables} and $\ms p_\sigma$ is the vacuum momentum conjugate to $\hc_\sigma$. The vacuum kinetic and potential matrices, $\ms K_\sigma$ and $\ms V_\sigma$, are collected in Table~\ref{tab:vacuum}.

\begin{table}[t]
\caption{Vacuum gravitational matrices by sector. In the homogeneous sectors $\ms V_\sigma=0$. Localized entries are $2\times2$ blocks acting on the $r=1,2$ real Fourier components, with $(a,b)$ labeling the scalar variables $\alpha,\phi$ in the scalar sector and the polarizations $1,2$ in the vector and tensor sectors. A dash denotes an absent momentum block. Symmetric entries are listed once and unlisted entries vanish.}
\label{tab:vacuum}
\begin{ruledtabular}
\begin{tabular}{llcc}
$\sigma$ & $(a,b)$ & $(\ms K_\sigma)_{ab}$ & $(\ms V_\sigma)_{ab}$\\
\hline
$\iso,V$ & & $-\dfrac{2\kappa}{3}$\rule[-2.2ex]{0pt}{5.6ex} & $0$\\
$\aniso,V$ & & $4\kappa\,\one_5$\rule[-1.4ex]{0pt}{4ex} & $0$\\
\hline
$\bk,0$ & $(\alpha,\phi)$ & --- & $\dfrac{2k^2}{\kappa}\,\one_2$\rule[-2.2ex]{0pt}{5.6ex}\\
 & $(\phi,\phi)$ & $-\dfrac\kappa6\,\one_2$ & $-\dfrac{2k^2}{\kappa}\,\one_2$\rule[-2.2ex]{0pt}{5.6ex}\\
$\bk,1$ & $(a,b)$ & --- & $-\dfrac{k^2}{2\kappa}\,\delta_{ab}\one_2$\rule[-2.2ex]{0pt}{5.6ex}\\
$\bk,2$ & $(a,b)$ & $4\kappa\,\delta_{ab}\one_2$ & $\dfrac{k^2}{4\kappa}\,\delta_{ab}\one_2$\rule[-2.2ex]{0pt}{5.6ex}\\
\end{tabular}
\end{ruledtabular}
\end{table}

\subsection{Environmental action}

An environment modifies the vacuum gravitational action by changing the momentum conjugate to the metric and by adding new terms and DOFs to the Hamiltonian. To isolate these terms, we evaluate the vacuum constraint densities on the metric canonical variables $(\gamma_{ij},\pi^{ij})$ of the coupled theory and define the environmental parts as the remainder,
\begin{equation}
\begin{aligned}
\Hc&=\Hc_g(\gamma,\pi)+\Hc_\env,\\
\Hc_i&=\Hc_{i,g}(\gamma,\pi)+\Hc_{i,\env}.
\end{aligned}
\label{eq:envsplit}
\end{equation}
These remainders include the environmental dynamics, the couplings between metric and environment, and corrections to the vacuum gravitational Hamiltonian. The corresponding Hamiltonian contribution is
\begin{multline}
H_{\env,V}=\int_{\Omega_V}\!\dd^3x\,\bigl(N\Hc_\env+N^i\Hc_{i,\env}\bigr)\\
-\oint_{\partial\Omega_V}\!n_i\,\mathscr{B}^i\,\dd S.
\label{eq:Henv}
\end{multline}
At quadratic order, both the total action and the vacuum reference action, evaluated on $(\gamma_{ij},\pi^{ij})$, split into the independent $\sigma$ sectors established above. Their difference, $S^{(2)}_\env$, inherits this splitting, so that in each sector
\begin{equation}
S^{(2)}_\sigma=S^{(2)}_{g,\sigma}+S^{(2)}_{\env,\sigma},\qquad H^{(2)}_\sigma=H^{(2)}_{g,\sigma}+H^{(2)}_{\env,\sigma},
\label{eq:genvsplit}
\end{equation}
where the gravitational parts are the vacuum expressions of Eq.~\eqref{eq:vacuummatrix} evaluated on $\pi_\sigma$, the momentum conjugate to $\hc_\sigma$ in the gravity--environment theory.

Following the structure of Eqs.~\eqref{eq:Sbulk2} and~\eqref{eq:shom}, the environmental action in each sector can be formally written in matrix notation as
\begin{equation}
\begin{aligned}
S^{(2)}_{\env,\sigma}&=\int_I\!\dd t\,\Bigl[P_\sigma^\tr\dot Q_\sigma-H^{(2)}_{\env,\sigma}\Bigr],\\
H^{(2)}_{\env,\sigma}&\equiv\frac12\,\pi_\sigma^\tr\Delta\ms K_\sigma\pi_\sigma+\frac12\,h_\sigma^\tr\Delta\ms V_\sigma h_\sigma\\
&\quad+h_\sigma^\tr\ms L_\sigma Z_\sigma+\pi_\sigma^\tr\ms R_\sigma Z_\sigma+\frac12\,Z_\sigma^\tr\ms E_\sigma Z_\sigma.
\end{aligned}
\label{eq:envmatrix}
\end{equation}
Here $\Delta\ms K_\sigma$ and $\Delta\ms V_\sigma$ are the environmental corrections to the vacuum kinetic and potential matrices, $\ms L_\sigma$ and $\ms R_\sigma$ couple the environment to the metric variables and to their momenta, and $\ms E_\sigma$ is the environmental quadratic form. Their entries are second derivatives of $\Hc_\env$ (first derivatives, for the lapse and shift rows) evaluated at the background; the explicit expressions are collected in Appendix~\ref{app:matrices}. Within each sector, the coefficients are real and independent of $(t,\bx)$, since the background is constant, while in the localized sectors they may depend on $\bk$.

\section{Caldeira--Leggett formulation}
\label{sec:CL}

Combining the gravitational and environmental matrix actions in Eqs.~\eqref{eq:vacuummatrix} and~\eqref{eq:envmatrix} according to the decomposition in Eq.~\eqref{eq:genvsplit} gives the total quadratic action in each sector,
\begin{equation}
\begin{aligned}
S^{(2)}_\sigma&=\int_I\!\dd t\,\Bigl[\pi_\sigma^\tr\dot h^{\mathrm c}_\sigma+P_\sigma^\tr\dot Q_\sigma-H^{(2)}_\sigma\Bigr],\\
H^{(2)}_\sigma&=\frac12\,\pi_\sigma^\tr\widehat{\ms K}_\sigma\pi_\sigma+\frac12\,h_\sigma^\tr\widehat{\ms V}_\sigma h_\sigma+h_\sigma^\tr\ms L_\sigma Z_\sigma\\
&\quad+\pi_\sigma^\tr\ms R_\sigma Z_\sigma+\frac12\,Z_\sigma^\tr\ms E_\sigma Z_\sigma,
\end{aligned}
\label{eq:totalH}
\end{equation}
where $\widehat{\ms K}_\sigma\equiv\ms K_\sigma+\Delta\ms K_\sigma$ and $\widehat{\ms V}_\sigma\equiv\ms V_\sigma+\Delta\ms V_\sigma$ include the environmental corrections. The canonical construction below assumes that $\widehat{\ms K}_\sigma$ is invertible or, equivalently, that the kinetic term of the canonical metric variables remains nondegenerate in the presence of the environment. This holds in particular for weak environmental perturbations, where $\Delta\ms K_\sigma$ is small compared to $\ms K_\sigma$.

We now express the environmental action within each block $\sigma$ as a harmonic reservoir with bilinear coordinate--coordinate couplings to the metric variables $h_\sigma$. In the following, the sector label $\sigma$ is left implicit when working in a fixed block.

\subsection{Time parity of the environmental couplings}

Time-reversal invariance of both the action and the background implies invariance of the quadratic action, by the same expansion argument used to establish rotational invariance in Eq.~\eqref{eq:S2rotinv}. Thus,
\begin{equation}
\lim_{V\to\infty}\Bigl(\widetilde S^{(2)}_V\bigl[\Trev\vartheta(c-t,\bx)\bigr]-\widetilde S^{(2)}_V\bigl[\vartheta(t,\bx)\bigr]\Bigr)=0,
\label{eq:Tinv}
\end{equation}
with $c\equiv t_i+t_f$.
Since $\Trev$ commutes with rotations, it also commutes with the projectors in Eq.~\eqref{eq:projector},
\begin{equation}
\bigl[\Trev,P^{SO(3)}_j\bigr]=0,\qquad\bigl[\Trev,P^{SO(2)}_\lambda\bigr]=0.
\label{eq:Tcommutes}
\end{equation}
Therefore, Eq.~\eqref{eq:Tinv} holds within every sector $\sigma$. In Poisson gauge, the homogeneous, scalar and tensor metric variables are even, whereas the vector variables are odd.\footnote{Under $t\mapsto c-t$, the tensor transformation law gives even parity to $g_{00}$ and $g_{ij}$, and odd parity to $g_{0i}$. The stated parities then follow from Eqs.~\eqref{eq:homogeneousmetric} and~\eqref{eq:Poisson}.} Since $\Trev$ acts on the environment as a point transformation squaring to the identity, we diagonalize it on the environmental coordinates and, where needed, exchange a coordinate with its momentum through $(Q,P)=(p,-q)$. This gives environmental coordinates with the same time parity as the metric coordinates, so
\begin{equation}
\Trev(h,Q,\pi,P)=(\epsilon h,\epsilon Q,-\epsilon\pi,-\epsilon P),\qquad\epsilon=\pm1.
\label{eq:parities}
\end{equation}
For an odd metric sector this exchanges the environmental coordinate and momentum parities before oscillator normalization.

Off-shell invariance then requires each quadratic Hamiltonian term to be even. In particular, bath terms bilinear in $Q$ and $P$, and mixed terms $hP$, $\pi Q$ and $h\pi$, are excluded. Thus,
\begin{equation}
\ms E=\begin{pmatrix}\ms E_Q&0\\0&\ms E_P\end{pmatrix},\qquad\ms L=(\ms L_Q,0),\qquad\ms R=(0,\ms R_P),
\label{eq:blockstructure}
\end{equation}
and the total Hamiltonian takes the form
\begin{multline}
H^{(2)}=\frac12\,\pi^\tr\widehat{\ms K}\pi+\frac12\,h^\tr\widehat{\ms V}h+h^\tr\ms L_QQ\\
+\pi^\tr\ms R_PP+\frac12\,Q^\tr\ms E_QQ+\frac12\,P^\tr\ms E_PP.
\label{eq:Hparity}
\end{multline}

\subsection{Canonical removal of momentum mixing}

We define
\begin{equation}
\ms S\equiv\bigl(\ms R_P^\tr\widehat{\ms K}^{-1},0\bigr),\qquad\text{with}\qquad\ms Sh=\ms R_P^\tr\widehat{\ms K}^{-1}\hc,
\label{eq:Sdef}
\end{equation}
for $h=(\hc,\hn)^\tr$. Thus only $\hc$ enters the bath-coordinate shift in the transformation
\begin{equation}
\begin{gathered}
h'=h,\qquad Y=Q-\ms Sh,\\
\Pi=\pi+\widehat{\ms K}^{-1}\ms R_PP,\qquad P_Y=P.
\end{gathered}
\label{eq:canonicalshift}
\end{equation}
It is canonical, since
\begin{equation}
\pi^\tr\dd\hc+P^\tr\dd Q=\Pi^\tr\dd\hc+P_Y^\tr\dd Y.
\label{eq:oneform}
\end{equation}
In particular, the transformation leaves the metric configuration variables unchanged, so they keep their geometric meaning. Substituting into Eq.~\eqref{eq:Hparity} gives
\begin{multline}
H^{(2)}=\frac12\,\Pi^\tr\widehat{\ms K}\,\Pi+\frac12\,h^\tr\widetilde{\ms V}h+h^\tr\widetilde{\ms L}\,Y\\
+\frac12\,Y^\tr\ms E_QY+\frac12\,P_Y^\tr\widetilde{\ms E}_PP_Y,
\label{eq:Hshifted}
\end{multline}
where
\begin{equation}
\begin{aligned}
\widetilde{\ms E}_P&\equiv\ms E_P-\ms R_P^\tr\widehat{\ms K}^{-1}\ms R_P,\\
\widetilde{\ms L}&\equiv\ms L_Q+\ms S^\tr\ms E_Q,\\
\widetilde{\ms V}&\equiv\widehat{\ms V}+\ms L_Q\ms S+\ms S^\tr\ms L_Q^\tr+\ms S^\tr\ms E_Q\ms S.
\end{aligned}
\label{eq:tildematrices}
\end{equation}
There is now no mixed gravitational--environmental momentum term.

\subsection{Canonical oscillator coordinates}

To construct canonical bath oscillators, we apply the stability condition in Eq.~\eqref{eq:stability}. In the original variables, Hamilton's equation gives
\begin{equation}
\dot h^{\mathrm c}=\widehat{\ms K}\pi+\ms R_PP,\quad\text{so}\quad\pi\big|_{h=\dot h=0}=-\widehat{\ms K}^{-1}\ms R_PP.
\label{eq:fixedpi}
\end{equation}
Thus, the fixed-geometry condition becomes $h=0$ and $\Pi=0$. Restricting the Hamiltonian gives
\begin{equation}
H^{(2)}\big|_{h=0,\Pi=0}=\frac12\,Y^\tr\ms E_QY+\frac12\,P_Y^\tr\widetilde{\ms E}_PP_Y,
\label{eq:Hrestricted}
\end{equation}
and the restricted canonical one-form is $P_Y^\tr\dd Y$. The stability condition in Eq.~\eqref{eq:stability} therefore gives, in every homogeneous block and for almost every localized wavevector,\footnote{Let $\ms E_{\bk}=\mathrm{diag}(\ms E_Q,\widetilde{\ms E}_P)$ be the fixed-geometry environmental Fourier matrix. A negative eigenvalue would persist near some $\bk$ and allow a Schwartz perturbation with negative second variation, so stability requires $\ms E_{\bk}\geq0$. If $\det\ms E_{\bk}$ vanished identically, localizing a smooth null vector on a region of constant rank would give a nonzero perturbation with vanishing second variation, contradicting stability. As a nonzero rational function of $\bk$, $\det\ms E_{\bk}$ vanishes only on a set of measure zero, so $\ms E_{\bk}>0$ for almost every $\bk$. Definiteness is preserved by the sector decomposition and by canonical changes of basis.}
\begin{equation}
\ms E_Q>0,\qquad\widetilde{\ms E}_P>0.
\label{eq:positivity}
\end{equation}
By positive definiteness, there exists an orthogonal matrix $\ms O$ such that
\begin{equation}
\ms O^\tr\widetilde{\ms E}_P^{1/2}\ms E_Q\widetilde{\ms E}_P^{1/2}\ms O=\bm\omega^2,
\label{eq:diagonalization}
\end{equation}
where $\bm\omega=\mathrm{diag}(\omega_1,\dots,\omega_n)$ and $\omega_j>0$. The transformation $(Y,P_Y)\mapsto(x,p)$ with
\begin{equation}
Y=\widetilde{\ms E}_P^{1/2}\ms O\,x,\qquad P_Y=\widetilde{\ms E}_P^{-1/2}\ms O\,p
\label{eq:oscillatorcoords}
\end{equation}
is canonical, since $P_Y^\tr\dd Y=p^\tr\dd x$, and gives
\begin{equation}
H^{(2)}\big|_{h=0,\Pi=0}=\frac12\sum_j\bigl(p_j^2+\omega_j^2x_j^2\bigr),
\label{eq:oscillators}
\end{equation}
where $(x_j,p_j)$ are the environmental oscillator pairs. Since the background is constant, the transformation is time independent, so it preserves the parities of the canonical variables. The interaction term in Eq.~\eqref{eq:Hshifted} can then be formally written as $-h^\tr\ms Cx$, where
\begin{equation}
\ms C\equiv-\widetilde{\ms L}\,\widetilde{\ms E}_P^{1/2}\ms O
\label{eq:Cdef}
\end{equation}
collects the transformed coupling coefficients, with columns $c_j$.

\subsection{Caldeira--Leggett Hamiltonian}

Restoring the sector label $\sigma$, we express the coupled quadratic Hamiltonian of Eq.~\eqref{eq:Hshifted} in the reservoir oscillator coordinates and complete the squares to obtain the multidimensional CL form of Eq.~\eqref{eq:HCLmulti},
\begin{multline}
H^{(2)}_{\CL,\sigma}=\frac12\,\Pi_\sigma^\tr\ms M^{-1}_{\eff,\sigma}\Pi_\sigma+\frac12\,h_\sigma^\tr\ms V_{\eff,\sigma}h_\sigma\\
+\frac12\sum_j\left[p_{\sigma j}^2+\omega_{\sigma j}^2\left(x_{\sigma j}-\frac{c_{\sigma j}^\tr h_\sigma}{\omega_{\sigma j}^2}\right)^{\!2}\right],
\label{eq:HCLsigma}
\end{multline}
where $\Pi_\sigma$ and $p_{\sigma j}$ are conjugate to $\hc_\sigma$ and $x_{\sigma j}$. This is our main result. The effective mass and potential matrices are related to their vacuum values by
\begin{equation}
\ms M^{-1}_{\eff,\sigma}\equiv\ms K_\sigma+\Delta\ms K_\sigma,\qquad\ms V_{\eff,\sigma}\equiv\ms V_\sigma+\Delta\ms V_{\eff,\sigma},
\label{eq:MeffVeff}
\end{equation}
where the net potential correction is
\begin{align}
\Delta\ms V_{\eff,\sigma}&\equiv\widetilde{\ms V}_\sigma-\ms V_\sigma-\ms C_\sigma\bm\omega_\sigma^{-2}\ms C_\sigma^\tr\nonumber\\
&=\Delta\ms V_\sigma-\ms L_{Q,\sigma}\ms E_{Q,\sigma}^{-1}\ms L_{Q,\sigma}^\tr.
\label{eq:DeltaVeff}
\end{align}
The second equality follows from Eqs.~\eqref{eq:tildematrices} and~\eqref{eq:diagonalization}, which give $\ms C\bm\omega^{-2}\ms C^\tr=\widetilde{\ms L}\,\ms E_Q^{-1}\widetilde{\ms L}^\tr$. The effective potential is thus obtained by subtracting from the metric Hessian block the static response obtained by eliminating the environmental variables.

Compared with the original Hamiltonian in Eq.~\eqref{eq:totalH}, the environment is characterized by: (i) the frequencies $\omega_{\sigma j}$ and coupling vectors $c_{\sigma j}$, representing the environmental dynamics $\ms E_\sigma$ and the metric couplings $\ms L_\sigma$ and $\ms R_\sigma$; (ii) the effective mass matrix $\ms M_{\eff,\sigma}$ of the canonical metric variables, incorporating the environmental correction $\Delta\ms K_\sigma$ to the vacuum kinetic block $\ms K_\sigma$; and (iii) the effective potential $\ms V_{\eff,\sigma}$, incorporating the direct correction $\Delta\ms V_\sigma$ and the static environmental response through $\ms L_{Q,\sigma}$ and $\ms E_{Q,\sigma}$.

\medskip
In the usual CL prescription, the reservoir frequencies and couplings are encoded by a matrix spectral density, while the effective mass and potential are matched to those of the isolated system~\cite{weiss2012}. For gravity, this prescription gives
\begin{equation}
\Delta\ms K_\sigma=0,\qquad\Delta\ms V_{\eff,\sigma}=0,
\label{eq:CLprescription}
\end{equation}
preserving the vacuum kinetic term and quadratic potential given in Table~\ref{tab:vacuum}.

By spatial diffeomorphism invariance, the effective potential vanishes in both homogeneous metric sectors, independently of the matching prescription,
\begin{equation}
\ms V_{\eff,(\iso,V)}=0,\qquad\ms V_{\eff,(\aniso,V)}=0,
\label{eq:Veffzero}
\end{equation}
as shown in Appendix~\ref{app:Veffhom}.

\section{Reduced metric dynamics}
\label{sec:GLE}

\vspace{-1pt}
Following the CL formalism, we define for each sector $\sigma$ the matrix spectral density and damping kernel,
\begin{equation}
\begin{aligned}
\ms J_\sigma(\omega)&\equiv\frac\pi2\sum_j\frac{c_{\sigma j}c_{\sigma j}^\tr}{\omega_{\sigma j}}\,\delta(\omega-\omega_{\sigma j}),\\
\gamma_\sigma(t)&\equiv\frac2\pi\int_0^\infty\frac{\ms J_\sigma(\omega)}{\omega}\cos(\omega t)\,\dd\omega.
\end{aligned}
\label{eq:Jsigma}
\end{equation}
Solving the environmental equations of motion, the standard reduction procedure yields a GLE for the reduced metric dynamics,
\begin{multline}
\ms M^h_{\eff,\sigma}\ddot h_\sigma(t)+\ms V_{\eff,\sigma}h_\sigma(t)\\
+\int_0^t\gamma_\sigma(t-s)\,\dot h_\sigma(s)\,\dd s=\xi_\sigma(t),
\label{eq:GLE}
\end{multline}
where, for convenience, we define $\ms M^h_{\eff,\sigma}\equiv\mathrm{diag}(\ms M_{\eff,\sigma},0)$, which extends the effective mass matrix by zero to the noncanonical components $\hn_\sigma$ of $h_\sigma=(\hc_\sigma,\hn_\sigma)$. The rows for $\hn_\sigma$ have no acceleration term and must be solved together with the inherited gravitational constraints. The reservoir force takes the standard expression,
\begin{multline}
\xi_\sigma(t)=\sum_jc_{\sigma j}\biggl[\cos(\omega_{\sigma j}t)\biggl(x_{\sigma j}(0)-\frac{c_{\sigma j}^\tr h_\sigma(0)}{\omega_{\sigma j}^2}\biggr)\\
+\frac{\sin(\omega_{\sigma j}t)}{\omega_{\sigma j}}\,p_{\sigma j}(0)\biggr].
\label{eq:xisigma}
\end{multline}
Assigning a distribution for the reservoir initial data makes this force stochastic, as discussed below Eq.~\eqref{eq:xiscalar}.

\medskip
Under the CL prescription of Eq.~\eqref{eq:CLprescription}, the homogeneous dynamics of Eq.~\eqref{eq:GLE} reduce to
\begin{align}
-\frac{3}{2\kappa}\,\ddot\varphi_V+\int_0^t\!\gamma_{\iso,V}(t-s)\,\dot\varphi_V(s)\,\dd s&=\xi_{\iso,V},\label{eq:GLEiso}\\
\frac{1}{4\kappa}\,\ddot{\bm s}_V+\int_0^t\!\gamma_{\aniso,V}(t-s)\,\dot{\bm s}_V(s)\,\dd s&=\xi_{\aniso,V}.\label{eq:GLEaniso}
\end{align}
Thus, the isotropic perturbation $\varphi_V$ obeys a scalar GLE, while the anisotropic perturbation $\bm s_V=(s_{d,V})_{d=1}^5$ obeys a five-dimensional vector GLE. By Eq.~\eqref{eq:Veffzero}, these equations contain no potential term independently of the matching prescription, with the vacuum masses replaced by $\ms M_{\eff,\sigma}$. The anisotropic equation has the standard form of the GLE for free damped particles of positive mass, whereas in the isotropic equation the mass is negative. The mean dynamics of the isotropic sector are analyzed in Ref.~\cite{calzada2026iso}.

\medskip
For localized perturbations, Eq.~\eqref{eq:GLE} governs each Fourier--helicity mode $(\bk,\lambda)$ in real Fourier coordinates. To recover a position-space description, we recombine the real Fourier coordinates $h_\sigma$ of Table~\ref{tab:variables} into complex Fourier modes, and turn $\ms M^h_{\eff,\lambda}(\bk)$, $\ms V_{\eff,\lambda}(\bk)$ and $\gamma_\lambda(\tau,\bk)$ into their equivalent complex Fourier operators [see Eq.~\eqref{eq:complexreal}]. Then, the inverse Fourier transform gives the real SVT fields $h^\lambda_\ell$,
\begin{equation}
h^0_\ell=(\phi,\alpha)^\tr,\qquad h^1_\ell=(V_i),\qquad h^2_\ell=(h^{\TT}_{ij}),
\label{eq:hlambda}
\end{equation}
together with the real spatial kernels of $\ms M^h_{\eff,\lambda}(\bk)$, $\ms V_{\eff,\lambda}(\bk)$ and $\gamma_\lambda(\tau,\bk)$, which we denote by $\mathscr{M}^h_\lambda(\br)$, $\mathscr{V}_\lambda(\br)$ and $\Gamma_\lambda(\tau,\br)$. Writing $(K*_{\bx}u)(t,\bx)\equiv\int_{\RR^3}\dd^3y\,K(\bx-\by)\,u(t,\by)$ for spatial convolution, Fourier inversion yields the position-space GLE,
\begin{multline}
\mathscr{M}^h_\lambda*_{\bx}\ddot h^\lambda_\ell(t,\bx)+\mathscr{V}_\lambda*_{\bx}h^\lambda_\ell(t,\bx)\\
+\int_0^t\!\dd s\,\Gamma_\lambda(t-s)*_{\bx}\dot h^\lambda_\ell(s,\bx)=\xi^\lambda_\ell(t,\bx).
\label{eq:GLEposition}
\end{multline}
The real force $\xi^\lambda_\ell$ is reconstructed from the sector forces in the same way.

Under the CL prescription of Eq.~\eqref{eq:CLprescription}, the mass and potential convolutions reduce to a local differential operator $\mathscr{E}_\lambda$, so Eq.~\eqref{eq:GLEposition} becomes
\begin{equation}
\mathscr{E}_\lambda[h^\lambda_\ell](t,\bx)+\int_0^t\!\dd s\,\Gamma_\lambda(t-s)*_{\bx}\dot h^\lambda_\ell(s,\bx)=\xi^\lambda_\ell(t,\bx).
\label{eq:GLEvacuumoperator}
\end{equation}
The resulting $\mathscr{E}_\lambda$ is the vacuum gravitational operator, with sector expressions given by
\begin{align}
\mathscr{E}_0[h^0_\ell]&=\begin{pmatrix}-\dfrac6\kappa\,\partial_t^2\phi+\dfrac2\kappa\,\nabla^2(\phi-\alpha)\\[8pt]-\dfrac2\kappa\,\nabla^2\phi\end{pmatrix},\label{eq:E0}\\
\mathscr{E}_1[h^1_\ell]_i&=\frac{1}{2\kappa}\,\nabla^2V_i,\label{eq:E1}\\
\mathscr{E}_2[h^2_\ell]_{ij}&=\frac{1}{4\kappa}\bigl(\partial_t^2-\nabla^2\bigr)h^{\TT}_{ij}.\label{eq:E2}
\end{align}
In the absence of the reservoir, $\mathscr{E}_\lambda[h^\lambda_\ell]=0$ are the vacuum linearized Einstein equations in Poisson gauge: the scalar and vector equations are constraints, and the tensor equation is the wave equation for gravitational waves. The reservoir supplements each of them with a memory term, nonlocal in space and time, and a force. In particular, by Eqs.~\eqref{eq:GLEvacuumoperator} and~\eqref{eq:E2}, each tensor mode obeys the GLE of a damped harmonic oscillator of mass $1/(4\kappa)$ and frequency $k$.

\section{Reduced quantization in the metric variables}
\label{sec:quantum}

The CL formalism also provides a standard treatment for the quantum reduced dynamics, which motivates using the CL form of the quadratic Hamiltonian for canonical quantization. Since Eq.~\eqref{eq:HCLsigma} is expressed in Poisson gauge, we adopt reduced quantization. To implement it without solving the constraints, preserving a description in terms of the original metric variables, we use the Dirac formalism~\cite{dirac1964,henneaux1992} to describe the classical symplectic structure.

\subsection{Dirac constraint formalism}

Following the Dirac construction, we adjoin momenta $\Pin_\sigma$ to $\hn_\sigma$ and collect the extended pairs as
\begin{equation}
\bm q_\sigma=\begin{pmatrix}\hc_\sigma\\ x_\sigma\\ \hn_\sigma\end{pmatrix},\qquad\bm p_\sigma=\begin{pmatrix}\Pi_\sigma\\ p_\sigma\\ \Pin_\sigma\end{pmatrix},\qquad z_\sigma=\begin{pmatrix}\bm q_\sigma\\ \bm p_\sigma\end{pmatrix}.
\label{eq:extendedpairs}
\end{equation}
The corresponding canonical two-form is
\begin{equation}
\Omega=\int_{\Ind}\!\dd\nu(\sigma)\,\delta\bm q_\sigma^\tr\wedge\delta\bm p_\sigma.
\label{eq:twoform}
\end{equation}
For scalar functionals $F[z]$, $G[z]$ whose functional derivatives admit the integral representation
\begin{equation}
\delta F[z]=\int_{\Ind}\!\dd\nu(\sigma)\,\biggl[\Bigl(\frac{\delta F}{\delta\bm q_\sigma}\Bigr)^{\!\tr}\delta\bm q_\sigma+\Bigl(\frac{\delta F}{\delta\bm p_\sigma}\Bigr)^{\!\tr}\delta\bm p_\sigma\biggr],
\label{eq:functionalderivative}
\end{equation}
the Poisson bracket associated with the symplectic form of Eq.~\eqref{eq:twoform} is
\begin{multline}
\{F,G\}[z]=\int_{\Ind}\!\dd\nu(\sigma)\,\biggl[\Bigl(\frac{\delta F}{\delta\bm q_\sigma}\Bigr)^{\!\tr}\frac{\delta G}{\delta\bm p_\sigma}\\
-\Bigl(\frac{\delta F}{\delta\bm p_\sigma}\Bigr)^{\!\tr}\frac{\delta G}{\delta\bm q_\sigma}\biggr].
\label{eq:Poissonbracket}
\end{multline}
Evaluating the bracket on the phase-space variables yields the elementary bracket kernels,
\begin{equation}
\begin{gathered}
\{\bm q_\sigma,\bm p_{\sigma'}^\tr\}=\delta_\nu(\sigma,\sigma')\,\one,\\
\{\bm q_\sigma,\bm q_{\sigma'}^\tr\}=\{\bm p_\sigma,\bm p_{\sigma'}^\tr\}=0,
\end{gathered}
\label{eq:elementarybrackets}
\end{equation}
where $\one$ denotes the identity on sector components and $\delta_\nu$ is defined by $\int_{\Ind}\dd\nu(\sigma')\,\delta_\nu(\sigma,\sigma')f_{\sigma'}\equiv f_\sigma$, so
\begin{equation}
\begin{aligned}
\delta_\nu\bigl((s,V),(s',V)\bigr)&=\frac{\delta_{ss'}}{V},\qquad s,s'\in\{\iso,\aniso\},\\
\delta_\nu\bigl((\bk,\lambda),(\bk',\lambda')\bigr)&=(2\pi)^3\delta_{\lambda\lambda'}\,\delta^3(\bk-\bk').
\end{aligned}
\label{eq:deltanu}
\end{equation}
Since $\delta_\nu$ is a distribution, these kernels acquire meaning only after smearing with test functions. Defining $z[f]\equiv\int_{\Ind}\dd\nu(\sigma)\,f_\sigma^\tr z_\sigma$ acting on suitable test functions $f=(f^q,f^p)$, Eq.~\eqref{eq:elementarybrackets} is equivalent to
\begin{equation}
\{z[f],z[g]\}=\int_{\Ind}\!\dd\nu(\sigma)\,\bigl[(f^q_\sigma)^\tr g^p_\sigma-(f^p_\sigma)^\tr g^q_\sigma\bigr].
\label{eq:smearedbracket}
\end{equation}
Throughout, all brackets are understood in this smeared sense.

The dynamics take place on the surface $\{\Pin_\sigma=0\}$, which is enforced by introducing a Lagrange multiplier $u_\sigma$ in the extended action
\begin{equation}
\begin{aligned}
S^{(2)}_{\mathrm{ext}}[z,u]&=\int_I\!\dd t\,\biggl[\int_{\Ind}\!\dd\nu(\sigma)\,\bm p_\sigma^\tr\dot{\bm q}_\sigma-H^{(2)}_{\mathrm{ext}}\biggr],\\
H^{(2)}_{\mathrm{ext}}[z,u]&=\int_{\Ind}\!\dd\nu(\sigma)\,\Bigl[H^{(2)}_{\CL,\sigma}+u_\sigma^\tr\Pin_\sigma\Bigr].
\end{aligned}
\label{eq:extendedaction}
\end{equation}
Variation with respect to $u_\sigma$ imposes the primary constraints
\begin{equation}
\Pin_\sigma\approx0,
\label{eq:primary}
\end{equation}
where $\approx$ denotes equality on the constraint surface, and their preservation in time gives the secondary constraints
\begin{equation}
\{\Pin_\sigma,H^{(2)}_{\mathrm{ext}}\}=-\frac{\partial H^{(2)}_{\CL,\sigma}}{\partial\hn_\sigma}\approx0.
\label{eq:secondary}
\end{equation}
Preserving each new constraint in time generates further constraints, fixes multipliers $u_\sigma$, or holds identically, until no independent constraints remain. Since primary constraints involve only the scalar and vector sectors, which decouple from the rest, the whole constraint set is confined to those two sectors. Any residual gauge freedom, manifesting as null directions on the constraint surface, is removed by adding further constraints. The resulting set $\{\chi_\alpha(\sigma)\}$ is second class, meaning that its bracket kernel
\begin{equation}
\mathscr{D}_{\alpha\beta}(\sigma,\sigma')\equiv\{\chi_\alpha(\sigma),\chi_\beta(\sigma')\}
\label{eq:Diracmatrix}
\end{equation}
admits an inverse distribution, with
\begin{multline}
\sum_\beta\int_{\Ind}\!\dd\nu(\tau)\,\mathscr{D}_{\alpha\beta}(\sigma,\tau)\,(\mathscr{D}^{-1})_{\beta\gamma}(\tau,\sigma')\\
=\delta_{\alpha\gamma}\,\delta_\nu(\sigma,\sigma'),
\label{eq:Diracinverse}
\end{multline}
and similarly for the reverse composition.

For a second-class set, the Dirac bracket restricts the symplectic structure to the constraint surface without requiring an explicit reduction of the observables. It reads
\begin{multline}
\{F,G\}_D=\{F,G\}-\int_{\Ind}\!\dd\nu(\sigma)\int_{\Ind}\!\dd\nu(\sigma')\\
\times\sum_{\alpha,\beta}\{F,\chi_\alpha(\sigma)\}\,(\mathscr{D}^{-1})_{\alpha\beta}(\sigma,\sigma')\,\{\chi_\beta(\sigma'),G\}.
\label{eq:Diracbracket}
\end{multline}
It satisfies $\{\chi[\eta],F\}_D=0$ for any $F$, so the formalism is equivalent to imposing the constraints strongly. For observables without explicit time dependence, the reduced evolution is
\begin{equation}
\dot F\approx\{F,H^{(2)}_{\CL}\}_D,\qquad H^{(2)}_{\CL}[z]\equiv\int_{\Ind}\!\dd\nu(\sigma)\,H^{(2)}_{\CL,\sigma}.
\label{eq:reducedevolution}
\end{equation}

\subsection{Reduced phase-space canonical quantization}

We quantize the theory in a regular irreducible representation of its Weyl relations algebra, satisfying
\begin{equation}
\begin{gathered}
\ms W_D(f)\,\ms W_D(g)=e^{-\frac{i\hbar}{2}\mathscr{B}_D(f,g)}\,\ms W_D(f+g),\\
\ms W_D(f)^*=\ms W_D(-f),\qquad\ms W_D(0)=\one,
\end{gathered}
\label{eq:Weyl}
\end{equation}
where $\mathscr{B}_D(f,g)\equiv\{z[f],z[g]\}_D$ for test functions $f,g$. In finite dimensions, existence follows from linear equivalence of the Dirac bracket on the constraint surface and the canonical Poisson bracket, allowing the usual Schr\"odinger Weyl representation to be transferred to the algebra defined by the Dirac bracket. In the sectors without constraints the Dirac bracket coincides with the canonical Poisson bracket, and the standard Schr\"odinger representation gives an explicit construction. From the Stone--von Neumann theorem, such a representation is unique up to unitary equivalence~\cite{derezinski2022}.

Stone's theorem identifies the phase-space smeared operators with self-adjoint generators,
\begin{equation}
\begin{gathered}
\ms W_D(tf)=e^{it\widehat z[f]},\qquad\text{equivalently,}\\
\widehat z[f]\psi=-i\frac{\dd}{\dd t}\ms W_D(tf)\psi\Big|_{t=0}.
\end{gathered}
\label{eq:Stone}
\end{equation}
On a common invariant domain, the Weyl relations give, in the original variables,
\begin{equation}
[\widehat z_\sigma,\widehat z_{\sigma'}^{\,\tr}]=i\hbar\,\{z_\sigma,z_{\sigma'}^\tr\}_D\,\one,\qquad\widehat\chi_\alpha(\sigma)=0.
\label{eq:commutators}
\end{equation}
The corresponding Heisenberg equations are
\begin{equation}
\dot{\widehat z}_\sigma=\frac{1}{i\hbar}\bigl[\widehat z_\sigma,\widehat H^{(2)}_{\CL}\bigr]=\widehat{\{z_\sigma,H^{(2)}_{\CL}\}_D}.
\label{eq:Heisenberg}
\end{equation}
The last equality is exact because $H^{(2)}_{\CL}$ is quadratic and the Dirac kernels are independent of the phase-space point.

\medskip
The linear Heisenberg equations have the same form as the classical Hamiltonian equations. The reservoir elimination leading to Eq.~\eqref{eq:GLE} therefore applies directly at the operator level, giving the quantum GLE
\begin{multline}
\ms M^h_{\eff,\sigma}\ddot{\widehat h}_\sigma(t)+\ms V_{\eff,\sigma}\widehat h_\sigma(t)\\
+\int_0^t\gamma_\sigma(t-s)\,\dot{\widehat h}_\sigma(s)\,\dd s=\widehat\xi_\sigma(t),
\label{eq:quantumGLE}
\end{multline}
with the same coefficients and memory kernel as in the classical equation. The force is the operator counterpart of Eq.~\eqref{eq:xisigma},
\begin{multline}
\widehat\xi_\sigma(t)=\sum_jc_{\sigma j}\biggl[\cos(\omega_{\sigma j}t)\biggl(\widehat x_{\sigma j}(0)-\frac{c_{\sigma j}^\tr\widehat h_\sigma(0)}{\omega_{\sigma j}^2}\biggr)\\
+\frac{\sin(\omega_{\sigma j}t)}{\omega_{\sigma j}}\,\widehat p_{\sigma j}(0)\biggr].
\label{eq:quantumforce}
\end{multline}

\subsection{Thermal reservoir}

Following the CL treatment~\cite{weiss2012,breuer2007}, we can consider the harmonic reservoir in a thermal equilibrium state at temperature $T=1/(k_B\beta)$. Denoting the reservoir Hamiltonian by
\begin{multline}
\widehat H_R[\widehat h(0)]\equiv\frac12\int_{\Ind}\!\dd\nu(\sigma)\sum_j\biggl[\widehat p_{\sigma j}^{\,2}\\
+\omega_{\sigma j}^2\biggl(\widehat x_{\sigma j}-\frac{c_{\sigma j}^\tr\widehat h_\sigma(0)}{\omega_{\sigma j}^2}\biggr)^{\!2}\biggr],
\label{eq:HR}
\end{multline}
the thermal state reads
\begin{equation}
\begin{aligned}
\rho_{R,\beta}[\widehat h(0)]&=\frac{e^{-\beta\widehat H_R[\widehat h(0)]}}{Z_R[\widehat h(0)]},\\
Z_R[\widehat h(0)]&\equiv\operatorname{Tr}_R\,e^{-\beta\widehat H_R[\widehat h(0)]},
\end{aligned}
\label{eq:thermalstate}
\end{equation}
where $\operatorname{Tr}_R$ denotes the trace over the reservoir DOFs. In the unconstrained sectors, the phase-space variables satisfy canonical commutation relations, so the associated force averages take the standard expression~\cite{weiss2012,breuer2007},
\begin{equation}
\begin{aligned}
\langle\widehat\xi_\sigma(t)\rangle_\beta&=0,\\
\langle\widehat\xi_\sigma(t)\,\widehat\xi_{\sigma'}(s)^\tr\rangle_\beta&=\frac\hbar\pi\,\delta_\nu(\sigma,\sigma')\int_0^\infty\!\ms J_\sigma(\omega)\biggl\{\coth\!\Bigl(\frac{\beta\hbar\omega}{2}\Bigr)\\
&\quad\times\cos[\omega(t-s)]-i\sin[\omega(t-s)]\biggr\}\dd\omega.
\end{aligned}
\label{eq:thermalcorrelation}
\end{equation}
The thermal part enters through the cosine term, while the sine term is fixed by the canonical commutator. In the scalar and vector sectors, the force correlations follow instead from the commutation relations induced by the Dirac brackets, Eq.~\eqref{eq:commutators}. By Eq.~\eqref{eq:deltanu}, the force correlations of the homogeneous sectors are suppressed as $V^{-1}$.

\subsection{Infinite-volume limit of the homogeneous sectors}

The regulated action for the homogeneous sectors depends on the volume of the fiducial cell $V$ through the global prefactor in Eq.~\eqref{eq:unifiedaction} and through the dynamical variables, defined as the cell-average projections [see Eq.~\eqref{eq:projections}]. Physical results are recovered as $V\to\infty$, but giving this limit a precise meaning in the quantum theory requires identifying the Hilbert-space representations $\mathscr{H}_V$ defined for each volume. In what follows we suppress the sector label and write $(s,V)$ simply as $V$.

From Eq.~\eqref{eq:elementarybrackets}, the canonical commutation relations for the homogeneous phase-space variables are
\begin{equation}
\begin{aligned}
\bigl[\widehat h_{a,V},V\,\widehat\Pi_{b,V}\bigr]&=i\hbar\,\delta_{ab},\\
\bigl[\widehat x_{j,V},V\,\widehat p_{l,V}\bigr]&=i\hbar\,\delta_{jl},
\end{aligned}
\label{eq:homCCR}
\end{equation}
with all other elementary commutators vanishing. Thus, $(\widehat h_V,V\widehat\Pi_V)$ and $(\widehat x_V,V\widehat p_V)$ are ordinary canonical pairs. With $m=\dim h_V$ metric components and $\mathcal{N}-m$ reservoir oscillators, they admit the standard Schr\"odinger representation in $L^2(\RR^{\mathcal{N}})$,
\begin{equation}
\begin{aligned}
\widehat h_V(0)&=h,&\qquad V\,\widehat\Pi_V(0)&=-i\hbar\nabla_h,\\
\widehat x_V(0)&=x,&\qquad V\,\widehat p_V(0)&=-i\hbar\nabla_x.
\end{aligned}
\label{eq:Schrodinger}
\end{equation}
The Stone--von Neumann theorem then supplies unitary identifications $U_V:\mathscr{H}_V\to L^2(\RR^{\mathcal{N}})$, allowing us to analyze the $V\to\infty$ limit in this common representation.

Writing $\bm q=(h,x)^\tr\in\RR^{\mathcal{N}}$, and working in the representation of Eq.~\eqref{eq:Schrodinger}, the linearity of the homogeneous Heisenberg equations gives
\begin{equation}
\widehat h_V(t)=\ms A(t)\,\bm q-\frac{i\hbar}{V}\,\ms B(t)\nabla_{\bm q},\qquad\widehat h_\infty(t)\equiv\ms A(t)\,\bm q,
\label{eq:hVt}
\end{equation}
where $\ms A(t),\ms B(t)$ are real $m\times\mathcal{N}$ matrices independent of $V$. The momentum-dependent part of the homogeneous metric is therefore suppressed by a factor $\hbar/V$. The Weyl operators in the Schr\"odinger representation are defined as $\ms W(u,v)\equiv e^{iu^\tr\bm q+\hbar v^\tr\nabla_{\bm q}}$, with $u,v\in\RR^{\mathcal{N}}$. Using this definition in Eq.~\eqref{eq:hVt} we obtain
\begin{equation}
e^{i\bm k^\tr\widehat h_V(t)}=\ms W\Bigl(\ms A(t)^\tr\bm k,\frac1V\ms B(t)^\tr\bm k\Bigr),\qquad\bm k\in\RR^m.
\label{eq:Weylh}
\end{equation}
As $V\to\infty$, the Weyl parameters approach $(\ms A(t)^\tr\bm k,0)$. Strong continuity of the Weyl operators\footnote{Strong continuity means that $\|[\ms W(u_j,v_j)-\ms W(u,v)]\psi\|\to0$ whenever $(u_j,v_j)\to(u,v)$, for every fixed $\psi\in L^2(\RR^{\mathcal{N}})$.} then implies, for every fixed $t$ and $\bm k\in\RR^m$,
\begin{equation}
e^{i\bm k^\tr\widehat h_V(t)}\psi\longrightarrow e^{i\bm k^\tr\widehat h_\infty(t)}\psi,\qquad\psi\in L^2(\RR^{\mathcal{N}}).
\label{eq:strongconvergence}
\end{equation}

In particular, for each component $a$ and a fixed normalized state $\psi\in L^2(\RR^{\mathcal{N}})$ independent of $V$, the Cauchy--Schwarz inequality gives convergence of $\langle e^{ik\widehat h^a_V(t)}\rangle_\psi$ for every $k$. By the spectral theorem these expectation values are the characteristic functions of the probability distributions of the metric measurement outcomes.\footnote{Writing the spectral decomposition as $\widehat h^a_V(t)=\int_{\RR}\lambda\,\dd E_V(\lambda)$, the measurement probability measure is $\dd\mu_V(\lambda)=\langle\psi,\dd E_V(\lambda)\psi\rangle$. Its characteristic function is $\chi_V(k)=\langle e^{ik\widehat h^a_V(t)}\rangle_\psi=\int_{\RR}e^{ik\lambda}\,\dd\mu_V(\lambda)$, $k\in\RR$. Weak convergence $\mu_V\Rightarrow\mu_\infty$ means $\int_{\RR}F\,\dd\mu_V\to\int_{\RR}F\,\dd\mu_\infty$ for every bounded continuous $F$.} L\'evy's continuity theorem then gives weak convergence of these distributions and, for every bounded continuous $F$~\cite{billingsley1995},
\begin{equation}
\bigl\langle F\bigl(\widehat h^a_V(t)\bigr)\bigr\rangle_\psi\longrightarrow\bigl\langle F\bigl(\widehat h^a_\infty(t)\bigr)\bigr\rangle_\psi,\qquad F\in C_b(\RR).
\label{eq:weakconvergence}
\end{equation}
Thus, at fixed $\psi$ and a given time, the probability distribution of measurement outcomes of $\widehat h^a_V(t)$ converges weakly to that of $\widehat h^a_\infty(t)$. By the Heisenberg equation $\widehat\Pi_V=\ms M_\eff\dot{\widehat h}_V$, the same argument applies to each momentum component, with $\widehat\Pi_\infty=\ms M_\eff\dot{\widehat h}_\infty$.

\section{Discussion}
\label{sec:discussion}

The main result of this work is that, for homogeneous and localized perturbations of Minkowski spacetime, linearized gravity coupled to unconstrained bosonic DOFs takes the CL form, provided the kinetic term of the metric variables remains nondegenerate. The theory is assumed to be local and invariant under diffeomorphisms and time reversal, and to admit an ADM canonical formulation. In each sector, the environment is encoded by a harmonic reservoir, which arises from its second-order expansion around a homogeneous and isotropic stable equilibrium and couples only to the metric configuration variables. This representation is agnostic with respect to the microscopic nature of the environment, encompassing local tensor fields, nonlinear sigma models or effective DOFs that may be absent from the classical description.

After eliminating the reservoir, linearized gravity reduces in each sector to the GLE of Eq.~\eqref{eq:GLE}, in which the metric perturbations follow a generalized Brownian motion, with matrix coefficients in the sectors with several components. The CL framework then provides an established methodology and a physical interpretation for the reduced dynamics~\cite{weiss2012,breuer2007}. The influence of the environment is contained in an effective mass, an effective potential, which vanishes in both homogeneous sectors by diffeomorphism invariance, and a matrix spectral density, which weights each reservoir frequency by the strength of its coupling to the metric.

The reservoir can be taken in thermal equilibrium, so that the noise in the unconstrained sectors is a Gaussian process whose correlations are determined by the spectral density through the fluctuation--dissipation theorem. The same construction yields a reduced quantization in the original metric variables, with the constraints of the scalar and vector sectors handled through Dirac brackets. The Heisenberg equations then give a quantum GLE with the classical memory kernel and an operator-valued noise, whose thermal correlations persist at zero temperature.

The homogeneous perturbations require regularizing spatial integrals over $\RR^3$. Following a standard approach~\cite{ashtekar2011}, we have introduced a fiducial cell of volume $V$, which acts as an infrared regulator removed at the end by taking $V\to\infty$. The quadratic action then splits asymptotically into homogeneous and localized sectors, so that both kinds of perturbations are treated within a single framework. In the quantum theory, $V$ normalizes the commutators of the homogeneous variables, whose thermal fluctuations are suppressed as $V^{-1}$, and the probability distributions of the metric measurement outcomes converge as $V\to\infty$. A standard alternative is the 3-torus, on which $V$ is the physical volume~\cite{ashtekar2011}. However, it introduces Taub charge constraints~\cite{brill1973,higuchi1991,altas2019}, which in the isotropic sector take the form $H_{\CL}=0$~\cite{calzada2026iso}. This restriction on the initial data is incompatible with the canonical ensemble distribution associated with the reservoir.

\medskip
The present framework complements stochastic gravity and open EFTs approaches. As in open EFTs~\cite{salcedo2024,salcedo2026}, the description is agnostic with respect to the microscopic nature of the environment. Open EFTs, however, are constructed bottom-up, as the most general influence functional compatible with the imposed symmetries, and work in the Markovian limit. Here, the reduced dynamics follow from the CL form taken by the quadratic action of the metric and a generic environment. This provides a physical picture of the environment and of the reduced dynamics, encodes the environmental influence in the spectral density, and retains its full memory. Stochastic gravity~\cite{hu2004,hu2020} also retains memory, through dissipation and noise kernels given by the stress-tensor correlations of the environment. For environments coupled linearly to the metric, these reduce to correlations of the environmental fluctuations, the information that the CL form encodes in the spectral density. It describes, however, the metric as a classical stochastic field, whereas the CL form also gives the quantum dynamics of the metric perturbations. The setting is nevertheless more restricted than in those frameworks. The theory is assumed to be invariant under time reversal, and it is expanded to linear order around Minkowski spacetime with the environment at a stable equilibrium. The reduced dynamics therefore contain the tree-level contribution of the environment, linear in its fluctuations, while stochastic gravity also includes the one-loop contribution, quadratic in the matter fluctuations, which accounts for vacuum effects.

Independently of this work, Ref.~\cite{castroneto2026} has recently established a correspondence between the tensor sector and the CL model through the influence functional, without linearizing the environment. Each TT mode couples to the anisotropic stress of the environment, and its reduced dynamics coincide with those of a CL model with spectral density determined by the stress correlations. Beyond the correspondence, Ref.~\cite{castroneto2026} analyzes the decoherence of the tensor modes and determines the scales above which they behave classically in terrestrial, stellar and cosmological environments. Both approaches yield the same tensor oscillator mass $1/(4\kappa)$, and together they reinforce the CL description of linearized gravity.

The equivalence between linearized gravity and the CL model also connects gravitational dynamics with the theory of open quantum systems, in which this model is a paradigm across condensed-matter physics, quantum optics and chemical physics. Through this connection, gravitational problems may contribute new results to the study of open quantum systems in other fields, since they realize the CL model with features uncommon there, such as negative kinetic coefficients, anti-damping and constrained variables~\cite{calzada2026iso}. Conversely, the results and techniques developed for the CL model in those fields, such as exact master equations, decoherence analyses and numerical methods for strongly non-Markovian dynamics~\cite{weiss2012,breuer2007,tanimura2006}, may now be applied to metric perturbations.

\begin{acknowledgments}
P.V.C. acknowledges support from Generalitat Valenciana Grants No.~CIACIF/2021/268 and No.~CIBEFP/2026/145. P.B. acknowledges financial support from the Generalitat Valenciana through PROMETEO PROJECT CIPROM/2022/13 and Ministerio de Ciencia, Innovaci\'on y Universidades and Agencia Estatal de Investigaci\'on (AEI) under Project PID2025-171322NB-C21 (MICIU/AEI/10.13039/501100011033).
\end{acknowledgments}

\appendix

\section{Asymptotic estimates}
\label{app:estimates}

In this Appendix we prove the two asymptotic statements used in the main text: the vanishing of the first-order action, Eq.~\eqref{eq:firstorder}, and the convergence $S^{(2)}_V-\widetilde S^{(2)}_V\to0$ underlying Eq.~\eqref{eq:Stilde}.

\subsection{First-order action}

We decompose $\vartheta$ as in Eq.~\eqref{eq:homloc}, so the boundary variation becomes
\begin{multline}
\lim_{V\to\infty}\frac{\delta S_{\partial,V}}{\delta\Theta}\bigg|_{\Theta_0}[\vartheta]=\lim_{V\to\infty}\int\!\dd t\oint_{\partial\Omega_V}\!n_i\\
\times\sum_{|K|\leq D}\frac{\partial\mathscr{B}^i}{\partial(\partial_K\Theta^a)}\bigg|_{\Theta_0}\bigl(\partial_K\vartheta^a_\ell\bigr)\,\dd S=0,
\label{eq:boundaryvariation}
\end{multline}
where the $\vartheta_h$ term drops out because its coefficients are spatially constant and $\oint_{\partial\Omega_V}n_i\,\dd S=0$. The decay estimate in Eq.~\eqref{eq:decay} controls the localized part and implies the bound
\begin{multline}
\biggl|\oint_{\partial\Omega_V}\!\partial_K\vartheta^a_\ell(t,\bx)\,\dd S\biggr|\\
\leq C\sup_{\bx\in\partial\Omega_V}(1+|\bx|^2)^{-2}\,|\partial\Omega_V|=\mathcal{O}(V^{-2/3}).
\label{eq:boundarybound}
\end{multline}
Since $\Theta_0$ solves the field equations, integrating the bulk variation by parts leaves only boundary terms. The spatial ones vanish by the same argument as above, and the temporal ones vanish because of the Dirichlet conditions at $t_i$ and $t_f$. This completes the proof of Eq.~\eqref{eq:firstorder}.

\subsection{Asymptotic decoupling}

By Eqs.~\eqref{eq:S2split} and~\eqref{eq:shom},
\begin{multline}
S^{(2)}_V-\widetilde S^{(2)}_V=\underbrace{S^{(2)}_{\bulk,V}[\vartheta_{0,V}]-S^{(2)}_{\bulk,V}[\vartheta_\ell]}_{(a)}\\
+\underbrace{S^{(2)}_{\bulk,V}[\vartheta_\ell]-S^{(2)}_{\bulk,\RR^3}[\vartheta_\ell]}_{(b)}+\mathscr{R}_V,
\label{eq:difference}
\end{multline}
and each term tends to zero as $V\to\infty$. By homogeneity of the background, the quadratic bulk density $\mathscr{L}$ is a symmetric bilinear form in the fields and their derivatives with constant coefficients, so bounds on the fields carry over to bounds on $(a)$ and $(b)$.

\emph{Term (a).} Let $m_V(t)\equiv P_{h,V}\vartheta_\ell$, so $\vartheta_{0,V}=\vartheta_\ell-m_V$. The integrand of $(a)$ is then
\begin{multline}
\mathscr{L}(\vartheta_{0,V},\vartheta_{0,V})-\mathscr{L}(\vartheta_\ell,\vartheta_\ell)\\
=-2\mathscr{L}(m_V,\vartheta_\ell)+\mathscr{L}(m_V,m_V).
\label{eq:terma}
\end{multline}
Since $m_V$ is spatially constant, it enters only through $m_V$ and $\dot m_V$, both of order $\mathcal{O}(V^{-1})$ by Eq.~\eqref{eq:regularity} and compactness of $I$, because
\begin{multline}
\sup_{t\in I}\bigl\{|m_V|+|\dot m_V|\bigr\}\\
\leq\frac1V\sup_{t\in I}\bigl\{\|\vartheta_\ell\|_{L^1(\RR^3)}+\|\dot\vartheta_\ell\|_{L^1(\RR^3)}\bigr\}\leq\frac CV.
\label{eq:mVbound}
\end{multline}
Then, by Eq.~\eqref{eq:mVbound},
\begin{align}
\biggl|\int_{\Omega_V}\!\mathscr{L}(m_V,\vartheta_\ell)\,\dd^3x\biggr|&\leq C(|m_V|+|\dot m_V|)\nonumber\\
&\quad\times\Bigl(\|\dot\vartheta_\ell\|_{L^1}+\sum_{|K|\leq D}\|\partial_K\vartheta_\ell\|_{L^1}\Bigr),\nonumber\\
\biggl|\int_{\Omega_V}\!\mathscr{L}(m_V,m_V)\,\dd^3x\biggr|&\leq CV(|m_V|+|\dot m_V|)^2,
\label{eq:termabounds}
\end{align}
both of order $\mathcal{O}(V^{-1})$, so $(a)=\mathcal{O}(V^{-1})$.

\emph{Term (b).} This is minus the action of $\vartheta_\ell$ outside $\Omega_V$. The decay estimate of Eq.~\eqref{eq:decay} bounds the integral of $\mathscr{L}$ as
\begin{equation}
\begin{aligned}
|(b)|&\leq C|I|\int_{\RR^3\setminus\Omega_V}\!(1+|\bx|^2)^{-4}\,\dd^3x\\
&\leq4\pi C|I|\int_{R_V}^\infty\!r^{-6}\,\dd r=\mathcal{O}(V^{-5/3}),
\end{aligned}
\label{eq:termb}
\end{equation}
where $B_{R_V}\subset\Omega_V$ and $R_V=aV^{1/3}$ for some $a>0$.

\emph{Remainder.} The remainder $\mathscr{R}_V$ in Eq.~\eqref{eq:remainder} vanishes as $V\to\infty$. Its first term tends to zero by Eq.~\eqref{eq:firstorder}, and the other two terms are boundary fluxes. Their purely homogeneous parts integrate to zero, because the coefficients are spatially constant and $\oint_{\partial\Omega_V}n_i\,\dd S=0$. Contributions with a localized factor vanish too by the decay estimate of Eq.~\eqref{eq:boundarybound}; the correction $\vartheta_\ell-\vartheta_{0,V}=\frac1V\int_{\Omega_V}\vartheta_\ell\,\dd^3x$ is spatially constant, so the given bound also holds for terms containing $\vartheta_{0,V}$.


\section{Spatial rotations and time reversal}
\label{sec:symmetry}

For further details on these constructions, see Refs.~\cite{abraham1987,aston1991}.

\subsection{Rotation and helicity projectors}
\label{sec:projectors}

Let $G$ be a compact topological group and $\rho:G\to GL(\mathcal{V})$ a continuous representation on a finite-dimensional real vector space $\mathcal{V}$. Choosing a $G$-invariant inner product makes $\rho$ orthogonal, and hence completely reducible,
\begin{equation}
\mathcal{V}\simeq\bigoplus_{\alpha\in\widehat G}\mathcal{V}_\alpha^{\oplus m_\alpha},
\label{eq:isotypic}
\end{equation}
where $\widehat G$ denotes the set of equivalence classes of irreducible orthogonal representations of $G$ over $\RR$, $\mathcal{V}_\alpha$ is the space carrying a representative $\rho_\alpha$ of the class $\alpha$, and only finitely many multiplicities $m_\alpha$ are nonzero. For each $\alpha\in\widehat G$, the projector onto $\mathcal{V}_\alpha^{\oplus m_\alpha}$ is
\begin{equation}
P_\alpha=\frac{d_\alpha}{\delta_\alpha}\int_G\chi_\alpha(g)\,\rho(g)\,\dd\mu(g),
\label{eq:projector}
\end{equation}
where $\mu$ denotes the normalized Haar measure, $d_\alpha\equiv\dim_{\RR}\mathcal{V}_\alpha$, $\chi_\alpha(g)\equiv\operatorname{Tr}\rho_\alpha(g)$ and $\delta_\alpha\equiv\dim_{\RR}\operatorname{End}_G(\mathcal{V}_\alpha)\in\{1,2,4\}$, with $\operatorname{End}_G(\mathcal{V}_\alpha)$ the algebra of real-linear maps on $\mathcal{V}_\alpha$ commuting with every $\rho_\alpha(g)$. The projectors satisfy
\begin{equation}
\begin{gathered}
P_\alpha^2=P_\alpha,\qquad P_\alpha P_\beta=0\ \ (\alpha\neq\beta),\\
\sum_{\alpha\in\widehat G}P_\alpha=\mathrm{id}_{\mathcal{V}}.
\end{gathered}
\label{eq:projectorprops}
\end{equation}
If $B$ is a bilinear form on $\mathcal{V}$ invariant under $G$, $B[\rho(g)u,\rho(g)v]=B[u,v]$, each $P_\alpha$ is self-adjoint with respect to it, $B[P_\alpha u,v]=B[u,P_\alpha v]$, since $\chi_\alpha(g^{-1})=\chi_\alpha(g)$ and the Haar measure is invariant under $g\mapsto g^{-1}$. Hence, for $\alpha\neq\beta$,
\begin{equation}
B[P_\alpha u,P_\beta v]=B[u,P_\alpha P_\beta v]=0,
\label{eq:sectordecoupling}
\end{equation}
so components in different sectors do not couple. The same holds for bilinear functionals of $\mathcal{V}$-valued fields, with $\rho$ acting on their values.

\medskip
For $SO(3)$, the irreducible real representations are labeled by the spin $j=0,1,2,\dots$, with dimension $2j+1$ and $\delta_j=1$. The $SO(3)$-invariant sector is associated with the trivial representation $j=0$, whose projector is just the group average,
\begin{equation}
P^{SO(3)}_{\mathrm{inv}}\equiv P^{SO(3)}_0=\int_{SO(3)}\rho(R)\,\dd R.
\label{eq:Pinv}
\end{equation}
For a fixed $\bk\neq0$, the rotations about $\bk$ form the subgroup $SO(2)_{\bk}\equiv\{R\in SO(3):R\bk=\bk\}\cong\{R_\theta:\theta\in[0,2\pi)\}$. Its irreducible real representations are labeled by the helicity $\lambda=0,1,2,\dots$. The trivial representation $\rho_0(R_\theta)=1$ is one-dimensional, while those with $\lambda\geq1$ are two-dimensional and given by
\begin{equation}
\rho_\lambda(R_\theta)=\begin{pmatrix}\cos(\lambda\theta)&-\sin(\lambda\theta)\\ \sin(\lambda\theta)&\cos(\lambda\theta)\end{pmatrix}.
\label{eq:rholambda}
\end{equation}
Since $\chi_0=1$, $d_0=\delta_0=1$, while $\chi_\lambda(R_\theta)=2\cos(\lambda\theta)$ and $d_\lambda=\delta_\lambda=2$ for $\lambda\geq1$, the real helicity projectors read
\begin{equation}
\begin{aligned}
P^{SO(2)}_0&=\frac{1}{2\pi}\int_0^{2\pi}\rho(R_\theta)\,\dd\theta,\\
P^{SO(2)}_\lambda&=\frac1\pi\int_0^{2\pi}\cos(\lambda\theta)\,\rho(R_\theta)\,\dd\theta,\qquad\lambda\geq1.
\end{aligned}
\label{eq:helicityprojectors}
\end{equation}

\subsection{Point transformations and absence of mixing}
\label{sec:pointaction}

\prlsection{Point transformations}%
Let $g$ denote a rotation or time reversal, acting as in Eq.~\eqref{eq:groupaction}, with $\epsilon_g=1$ or $\epsilon_g=-1$, respectively. Changing the integration variable to $c-t$ for time reversal, the kinetic term of $S_V[g\Theta]$ becomes that of $S_V[\Theta]$ with the canonical one-form
\begin{equation}
\theta_V\equiv\int_{\Omega_V}\!\dd^3x\,\bigl(\pi^{ij}\dd\gamma_{ij}+p_I\dd q^I\bigr)
\label{eq:thetaV}
\end{equation}
replaced by $\epsilon_g\,g^*\theta_V$, while the Hamiltonian term contains no time derivatives. On static configurations only the latter survives, so $H_V$ is invariant. The integral of $\epsilon_g\,g^*\theta_V-\theta_V$ then vanishes along every trajectory, including arbitrarily short ones, so $g^*\theta_V=\epsilon_g\,\theta_V$. Let $Q=(\gamma_{ij},q^I)$, $P=(\pi^{ij},p_I)$ and $\lambda=(N,N^i)$, with contractions including the spatial integral, and write $g$ as $Q'=aQ+bP+e\lambda$ and $P'=cQ+dP+h\lambda$. Then $P'^\tr\dd Q'=\epsilon_gP^\tr\dd Q$. The coefficients of $P\,\dd Q$ give $d^\tr a=\epsilon_g\one$, so $a$ and $d$ are invertible. Those of $P\,\dd P$ and $P\,\dd\lambda$ then give $b=e=0$, and those of $Q\,\dd Q$ and $\lambda\,\dd Q$ give $c=h=0$. Thus
\begin{equation}
Q'=a_gQ,\qquad P'=\epsilon_g\,a_g^{-\tr}P,
\label{eq:pointaction}
\end{equation}
so $g$ acts on the canonical variables as a point transformation, independently of $N$ and $N^i$.

\smallskip
\prlsection{Absence of mixing}%
Since $\gamma_{ij}$ transforms through the pullback, in the decomposition $Q=(\gamma_{ij},q^I)$
\begin{equation}
a_g=\begin{pmatrix}A_g&0\\C_g&B_g\end{pmatrix},
\end{equation}
where $C_g$ mixes the environment with the metric. Since $a_{gh}=a_ga_h$, $C_{gh}=C_gA_h+B_gC_h$, and the invariance of the normalized Haar measure $\mu$ of $SO(3)\times\mathbb{Z}_2$ gives
\begin{equation}
L\equiv\int C_hA_h^{-1}\,\dd\mu(h),\qquad LA_g=B_gL+C_g.
\label{eq:Ldef}
\end{equation}
The point transformation
\begin{equation}
\tilde q^I=q^I-L^{Ikl}\gamma_{kl},\qquad\tilde\pi^{ij}=\pi^{ij}+L^{Iij}p_I,
\label{eq:nomixing}
\end{equation}
leaves $N$, $N^i$, $\gamma_{ij}$, $p_I$ and $\theta_V$ unchanged, so the action keeps the form of Eq.~\eqref{eq:SV} and its exact invariance. By Eq.~\eqref{eq:Ldef}, $\tilde q\mapsto B_g\tilde q$, and by Eq.~\eqref{eq:pointaction}, $\tilde\pi\mapsto\epsilon_gA_g^{-\tr}\tilde\pi$ and $p\mapsto\epsilon_gB_g^{-\tr}p$. Thus the environment is not mixed with the metric, and $\tilde\pi^{ij}$ transforms through the inverse transpose of the pullback, as a tensor field under rotations and odd under time reversal. The stability condition of Eq.~\eqref{eq:stability} is unaffected, since at fixed geometry the transformation only shifts $q^I$ by a constant.

\smallskip
\prlsection{General setting}%
Let the environmental canonical pairs take values in a $2n$-dimensional symplectic manifold $M$, and let rotations and time reversal act through a compact Lie group $G$ with a continuous surjective homomorphism $\varpi:G\to SO(3)\times\mathbb{Z}_2$, as
\begin{equation}
(g\cdot\Theta)(t,\bx)=\Phi_g\bigl(\Theta(\varpi(g)^{-1}\cdot(t,\bx))\bigr),\qquad g\in G,
\label{eq:Gaction}
\end{equation}
where $\Phi_g$ is a smooth map of field values with $\Phi_{gh}=\Phi_g\circ\Phi_h$. We assume that this action leaves $S_V$ and $\Theta_0$ invariant and acts on $N$, $N^i$ and $\gamma_{ij}$ through the pullback by $\varpi(g)$. For instance, the environment may be a nonlinear sigma model, $SU(2)$ may act instead of $SO(3)$, $\ker\varpi$ may contain internal symmetries, and time reversal may square to a nontrivial element of $\ker\varpi$.

By Darboux's theorem, coordinates around $\bar z\in M$ bring the symplectic term to the form $p_I\dot q^I$ of Eq.~\eqref{eq:SV}, up to a total time derivative that does not contribute for Dirichlet conditions at $t_i$ and $t_f$. The expansion of Sec.~\ref{sec:framework} then applies unchanged, and $\tilde\rho(g)\equiv D\Phi_g(\Theta_0)$ is a representation of $G$ by the chain rule. Linear perturbations transform as $\vartheta\mapsto\tilde\rho(g)\,\vartheta\circ\varpi(g)^{-1}$, while second-order ones acquire the term $\tfrac12D^2\Phi_g(\Theta_0)(\vartheta,\vartheta)$, admissible since products of Schwartz fields are Schwartz. Comparing the coefficients of $\varepsilon^2$ in $S_V[g\cdot\Theta_\varepsilon]=S_V[\Theta_\varepsilon]$, and using that $S^{(2)}_V-\widetilde S^{(2)}_V\to0$ for any admissible second-order term (Appendix~\ref{app:estimates}), gives
\begin{equation}
\lim_{V\to\infty}\Bigl(\widetilde S^{(2)}_V\bigl[\tilde\rho(g)\,\vartheta\circ\varpi(g)^{-1}\bigr]-\widetilde S^{(2)}_V[\vartheta]\Bigr)=0.
\label{eq:S2Ginv}
\end{equation}
The results above then apply to $\tilde\rho$ in the limit $V\to\infty$, with $G$ in place of $SO(3)\times\mathbb{Z}_2$. Afterward, every $k$ in $\mathcal{K}\equiv\tilde\rho(\ker\varpi)$ acts as the identity on the metric variables and by a point transformation $b_k$ on the environment. Averaging an inner product over the compact group $\mathcal{K}$ makes every $b_k$ orthogonal, so $b_k^{-\tr}=b_k$ in an orthonormal basis and its dual. The subspace $W^{\mathcal{K}}$ fixed by $\mathcal{K}$ and the span $W'$ of the ranges of $k-\one$ therefore consist of canonical pairs, apart from the metric variables in $W^{\mathcal{K}}$. For every $\mathcal{K}$-invariant bilinear functional $B$, $u$ with values in $W^{\mathcal{K}}$, $w$ and $k\in\mathcal{K}$,
\begin{equation}
B\bigl[u,(k-\one)w\bigr]=B[k^{-1}u,w]-B[u,w]=0.
\end{equation}
Applied to the quadratic action and to the symplectic form, this shows that perturbations with values in $W'$ decouple from the metric and from the rest of the environment, and we discard them. Since $\ker\varpi$ is normal in $G$, every $\tilde\rho(g)$ leaves $W^{\mathcal{K}}$ invariant and acts on it depending only on $\varpi(g)$. Thus $\tilde\rho$ induces on $W^{\mathcal{K}}$ a representation of $G/\ker\varpi\cong SO(3)\times\mathbb{Z}_2$, continuous since $\varpi$ is open, with $\Trev^2=\one$ and $[\Trev,\rho(R)]=0$. It acts by point transformations without mixing and leaves the quadratic action exactly invariant, so the derivation of the main text applies.

If $G$ is not compact, the same holds when some $L$ satisfies $LA_g=B_gL+C_g$ for every $g$, with the second variation at fixed geometry in Eq.~\eqref{eq:stability}, which is positive definite and preserved by every $k$, making every $b_k$ orthogonal.

\section{Environmental matrices}
\label{app:matrices}

We collect here the entries of the matrices appearing in the environmental quadratic Hamiltonian of Eq.~\eqref{eq:envmatrix}. The expressions use derivatives with respect to perturbation variables rather than the original fields. Since $\Theta-\Theta_0=\varepsilon\vartheta$, the two differ by a factor of $\varepsilon$ per derivative, so they coincide when formally setting $\varepsilon=1$.

\subsection{Homogeneous sectors}

Following Eq.~\eqref{eq:shom}, the matrix entries are second derivatives of $\Hc_\env$ with respect to the homogeneous canonical variables evaluated on the background $\Theta_0$. Denoting by $\pi_{\varphi,V}$ and $\pi_{d,V}$ the momenta conjugate to $\varphi_V$ and $s_{d,V}$, with $d,e=1,\dots,5$, the corrections to the vacuum matrices are
\begin{equation}
\begin{aligned}
\Delta\ms K_{\iso,V}&=\frac{\partial^2\Hc_\env}{\partial\pi_{\varphi,V}^2}\bigg|_{\Theta_0},\\
\Delta\ms V_{\iso,V}&=\frac{\partial^2\Hc_\env}{\partial\varphi_V^2}\bigg|_{\Theta_0},\\
(\Delta\ms K_{\aniso,V})_{de}&=\frac{\partial^2\Hc_\env}{\partial\pi_{d,V}\,\partial\pi_{e,V}}\bigg|_{\Theta_0},\\
(\Delta\ms V_{\aniso,V})_{de}&=\frac{\partial^2\Hc_\env}{\partial s_{d,V}\,\partial s_{e,V}}\bigg|_{\Theta_0},
\end{aligned}
\label{eq:homcorrections}
\end{equation}
and the couplings and the environmental matrix are
\begin{equation}
\begin{aligned}
(\ms L_{\iso,V})_B&=\frac{\partial^2\Hc_\env}{\partial\varphi_V\,\partial Z^B_\sigma}\bigg|_{\Theta_0},\\
(\ms R_{\iso,V})_B&=\frac{\partial^2\Hc_\env}{\partial\pi_{\varphi,V}\,\partial Z^B_\sigma}\bigg|_{\Theta_0},\\
(\ms L_{\aniso,V})_{dB}&=\frac{\partial^2\Hc_\env}{\partial s_{d,V}\,\partial Z^B_\sigma}\bigg|_{\Theta_0},\\
(\ms R_{\aniso,V})_{dB}&=\frac{\partial^2\Hc_\env}{\partial\pi_{d,V}\,\partial Z^B_\sigma}\bigg|_{\Theta_0},
\end{aligned}
\label{eq:homcouplings}
\end{equation}
and, for both $\sigma=(\iso,V)$ and $\sigma=(\aniso,V)$,
\begin{equation}
(\ms E_\sigma)_{AB}=\frac{\partial^2\Hc_\env}{\partial Z^A_\sigma\,\partial Z^B_\sigma}\bigg|_{\Theta_0}.
\label{eq:homE}
\end{equation}

\subsection{Localized sectors}

The coefficients follow from the environmental part of Eq.~\eqref{eq:Sbulk2}, expressed in real Fourier decomposition for helicity-projected fields $\vartheta_{\bk,\lambda}$ as in Eq.~\eqref{eq:localizedsplit}. With the conventions of Eq.~\eqref{eq:realFourier}, a spatial derivative with multi-index $K=(K_1,K_2,K_3)$ acts on each real Fourier vector $\mathscr{F}_{\bk}$ as
\begin{equation}
(\partial_K\mathscr{F})_{\bk}=\ms D_K\mathscr{F}_{\bk},\qquad\ms D_K\equiv\ms D_1^{K_1}\ms D_2^{K_2}\ms D_3^{K_3},
\label{eq:DK}
\end{equation}
with
\begin{equation}
\ms D_i\equiv k_i\begin{pmatrix}0&-1\\1&0\end{pmatrix},\qquad\ms D_0=\one_2.
\label{eq:Di}
\end{equation}
The entries of the matrices involved are therefore $2\times2$ blocks acting on the real Fourier components $r=1,2$. Symmetric entries are listed once, and unlisted entries vanish. Sums run over multi-indices $|K|,|L|\leq D$, and all derivatives are evaluated at $\Theta_0$. We denote by $\pi_\phi$ and $\pi_a$ the coupled-theory momenta conjugate to $\phi$ and $h_a$. Lapse and shift belong to $\hn_\sigma$ and have no canonical momentum entries.

The corrections $\Delta\ms K_\sigma$ and $\Delta\ms V_\sigma$ to the vacuum matrices are, in the scalar sector $\sigma=(\bk,0)$,
\begin{equation}
\begin{aligned}
(\Delta\ms V_\sigma)_{\alpha\phi}&=\sum_K\frac{\partial\Hc_\env}{\partial(\partial_K\phi)}\,\ms D_K,\\
(\Delta\ms V_\sigma)_{\phi\phi}&=\sum_{K,L}\frac{\partial^2\Hc_\env}{\partial(\partial_K\phi)\,\partial(\partial_L\phi)}\,\ms D_K^\tr\ms D_L,\\
(\Delta\ms K_\sigma)_{\phi\phi}&=\sum_{K,L}\frac{\partial^2\Hc_\env}{\partial(\partial_K\pi_\phi)\,\partial(\partial_L\pi_\phi)}\,\ms D_K^\tr\ms D_L,
\end{aligned}
\label{eq:scalarcorrections}
\end{equation}
in the vector sector $\sigma=(\bk,1)$, $(\Delta\ms V_\sigma)_{ab}=0$, and in the tensor sector $\sigma=(\bk,2)$,
\begin{equation}
\begin{aligned}
(\Delta\ms V_\sigma)_{ab}&=\sum_{K,L}\frac{\partial^2\Hc_\env}{\partial(\partial_Kh_a)\,\partial(\partial_Lh_b)}\,\ms D_K^\tr\ms D_L,\\
(\Delta\ms K_\sigma)_{ab}&=\sum_{K,L}\frac{\partial^2\Hc_\env}{\partial(\partial_K\pi_a)\,\partial(\partial_L\pi_b)}\,\ms D_K^\tr\ms D_L.
\end{aligned}
\label{eq:tensorcorrections}
\end{equation}

For the couplings $\ms L_\sigma$ and $\ms R_\sigma$, the index $a$ labels the scalar fields or the polarizations $1,2$, and $B$ labels the environmental variables in the same helicity sector. In the scalar sector,
\begin{equation}
\begin{aligned}
(\ms L_\sigma)_{\alpha B}&=\sum_K\frac{\partial\Hc_\env}{\partial(\partial_KZ^B_\sigma)}\,\ms D_K,\\
(\ms L_\sigma)_{\phi B}&=\sum_{K,L}\frac{\partial^2\Hc_\env}{\partial(\partial_K\phi)\,\partial(\partial_LZ^B_\sigma)}\,\ms D_K^\tr\ms D_L,\\
(\ms R_\sigma)_{\phi B}&=\sum_{K,L}\frac{\partial^2\Hc_\env}{\partial(\partial_K\pi_\phi)\,\partial(\partial_LZ^B_\sigma)}\,\ms D_K^\tr\ms D_L,
\end{aligned}
\label{eq:scalarcouplings}
\end{equation}
in the vector sector,
\begin{equation}
(\ms L_\sigma)_{aB}=\sum_K\epsilon^i_a\,\frac{\partial\Hc_{i,\env}}{\partial(\partial_KZ^B_\sigma)}\,\ms D_K,
\label{eq:vectorcouplings}
\end{equation}
and in the tensor sector,
\begin{equation}
\begin{aligned}
(\ms L_\sigma)_{aB}&=\sum_{K,L}\frac{\partial^2\Hc_\env}{\partial(\partial_Kh_a)\,\partial(\partial_LZ^B_\sigma)}\,\ms D_K^\tr\ms D_L,\\
(\ms R_\sigma)_{aB}&=\sum_{K,L}\frac{\partial^2\Hc_\env}{\partial(\partial_K\pi_a)\,\partial(\partial_LZ^B_\sigma)}\,\ms D_K^\tr\ms D_L.
\end{aligned}
\label{eq:tensorcouplings}
\end{equation}
The lapse and shift rows follow from the first derivatives in Eq.~\eqref{eq:Sbulk2}. Finally, the environmental quadratic form has the common expression
\begin{equation}
(\ms E_\sigma)_{AB}=\sum_{K,L}\frac{\partial^2\Hc_\env}{\partial(\partial_KZ^A_\sigma)\,\partial(\partial_LZ^B_\sigma)}\,\ms D_K^\tr\ms D_L
\label{eq:localizedE}
\end{equation}
for every $\sigma=(\bk,\lambda)$.

\section{Homogeneous effective potential}
\label{app:Veffhom}

In this Appendix we prove Eq.~\eqref{eq:Veffzero}. Let $D_s$ be a one-parameter family of time-independent spatial diffeomorphisms, with $D_0=\mathrm{id}$. Transforming all background fields gives a family of static solutions $\Theta_s=D_s^*\Theta_0$. Differentiating the full field equations along this family shows that its tangent
\begin{equation}
\vartheta_D\equiv\frac{\dd\Theta_s}{\dd s}\bigg|_{s=0}
\label{eq:tangent}
\end{equation}
solves the linearized equations. Write the metric and oscillator coordinates of such a homogeneous tangent\footnote{The canonical transformations used to obtain the CL variables are time independent, so the configuration remains static and homogeneous.} as $h=a$ and $x_j=b_j$. Hamilton's equations from Eq.~\eqref{eq:HCLsigma}, evaluated on this solution, give
\begin{equation}
\begin{aligned}
\dot h&=\ms M^{-1}_\eff\Pi=0,\qquad\dot x_j=p_j=0,\\
\dot\Pi&=-\ms V_\eff a+\sum_jc_j\Bigl(b_j-\frac{c_j^\tr a}{\omega_j^2}\Bigr)=0,\\
\dot p_j&=-\omega_j^2b_j+c_j^\tr a=0.
\end{aligned}
\label{eq:statictangent}
\end{equation}
Invertibility of $\ms M^{-1}_\eff$ gives $\Pi=0$, while the oscillator equations give $p_j=0$ and $b_j=c_j^\tr a/\omega_j^2$. The metric equation thus reduces to $\ms V_\eff a=0$.

To obtain tangents spanning both homogeneous sectors, consider the linear maps $D_s:\bx\mapsto e^{s\ms U/2}\bx$, with $\ms U$ a constant symmetric matrix. They preserve the homogeneity of the background, and the transformed metric $\gamma_{ij}(s)=(e^{s\ms U})_{ij}$ has tangent $a_{ij}=\ms U_{ij}$. In the decomposition of Eq.~\eqref{eq:homogeneousmetric}, the trace of $\ms U$ gives the isotropic component and its traceless part the anisotropic ones, so these tangents span both sectors as $\ms U$ varies. Therefore, Eq.~\eqref{eq:Veffzero} holds.

\medskip
The homogeneous cancellation can be relaxed if additional DOFs outside the present framework, such as fermionic or nonlocal DOFs, enter as prescribed data $\bar{\mathscr{B}}$. The action is then conditional, $S_{\bar{\mathscr{B}}}[g,z]$, and diffeomorphism invariance takes the form
\begin{equation}
S_{f^*\bar{\mathscr{B}}}[f^*g,f^*z]=S_{\bar{\mathscr{B}}}[g,z].
\label{eq:conditional}
\end{equation}
Therefore, only diffeomorphisms that leave $\bar{\mathscr{B}}$ invariant remain symmetries of the conditional action. Prescribing $\bar{\mathscr{B}}$ acts as a gauge fixing, which generically invalidates the argument above.

\bibliography{refs}

\end{document}